\documentclass[11pt,letterpaper,abstract=true]{scrartcl}
\usepackage[margin=1in]{geometry}
\usepackage[T1]{fontenc}
\usepackage{lmodern}
\usepackage{microtype}
\usepackage[UKenglish]{babel}
\usepackage{csquotes}
\usepackage{mathtools}
\usepackage{amssymb,amsthm,aliascnt}
\usepackage{booktabs}
\usepackage{xcolor}
\usepackage{etoolbox}
\usepackage{enumitem,needspace}
\usepackage{tikz}
\usepackage{xurl}
\usepackage[
  backend=biber,
  style=alphabetic,
  sorting=nyt,
  maxbibnames=99,
  giveninits=true,
  url=false
]{biblatex}
\DeclareFieldFormat[misc]{title}{%
  \iffieldundef{url}{\mkbibemph{#1}}{\href{\thefield{url}}{\mkbibemph{#1}}}}
\usepackage[hidelinks,unicode]{hyperref}
\usepackage[capitalise,noabbrev]{cleveref}
\hypersetup{
  colorlinks=true,
  linkcolor=blue!40!black,
  citecolor=blue!40!black,
  urlcolor=blue!40!black,
  pdftitle={The Approximation Threshold for Moldable Precedence Scheduling},
  pdfauthor={Klaus Jansen and Felix Ohnesorge},
  pdfsubject={Moldable scheduling, precedence constraints, approximation algorithms},
  pdfkeywords={moldable scheduling, minimum-cost flow, dynamic programming, hardness of approximation}
}
\numberwithin{equation}{section}
\theoremstyle{plain}
\newtheorem{theorem}{Theorem}
\newcommand{\sharedtheorem}[2]{%
  \newaliascnt{#1}{theorem}%
  \newtheorem{#1}[#1]{#2}%
  \aliascntresetthe{#1}%
  \crefname{#1}{#2}{#2s}%
  \Crefname{#1}{#2}{#2s}}
\sharedtheorem{lemma}{Lemma}
\sharedtheorem{corollary}{Corollary}
\crefname{corollary}{Corollary}{Corollaries}
\Crefname{corollary}{Corollary}{Corollaries}
\sharedtheorem{proposition}{Proposition}
\theoremstyle{definition}
\sharedtheorem{definition}{Definition}
\newcommand{\OPT}{\operatorname{OPT}}
\newcommand{\Cmax}{C_{\max}}

\setkomafont{disposition}{\normalfont\bfseries}
\setkomafont{title}{\normalfont\LARGE\bfseries}
\newcommand{\wt}{\operatorname{wt}}
\newcommand{\htp}{\operatorname{ht}}
\newcommand{\Pred}{\operatorname{Pred}}
\newcommand{\Succ}{\operatorname{Succ}}
\newcommand{\E}{\mathbb E}
\newcommand{\KL}{\operatorname{D}}
\newcommand{\yes}{\textnormal{\textsc{Yes}}}
\newcommand{\no}{\textnormal{\textsc{No}}}
\newcommand{\ind}{\mathbf 1}
\definecolor{deepblue}{RGB}{30,69,106}
\definecolor{deepteal}{RGB}{12,108,98}
\title{The Approximation Threshold for\\ Moldable Precedence Scheduling}

\author{%
    Klaus Jansen\thanks{Kiel University, kj@informatik.uni-kiel.de, \url{https://orcid.org/0000-0001-8358-6796}}
    \and
    Felix Ohnesorge\thanks{Kiel University, foh@informatik.uni-kiel.de, \url{https://orcid.org/0009-0003-8023-3380}}
}

\date{}
\AfterEndEnvironment{abstract}{%
  \par\smallskip
  {\small\noindent\textbf{Keywords.} Moldable scheduling, precedence constraints, approximation algorithms, inapproximability.
  \par
  \small\noindent\textbf{Funding.} Deutsche Forschungsgemeinschaft (DFG, German Research Foundation), project 453769249.}%
}
\begin{document}
\maketitle

\begin{abstract}
      In moldable job scheduling, we are given $n$ jobs and $m$ identical machines.
      For each job we may choose the number of machines on which to execute it.
      This number remains fixed throughout its execution.
      We assume that assigning more machines to a job does not increase its processing time and does not decrease its work.
      We consider the problem of minimising the makespan under arbitrary precedence constraints.

      For every fixed $\varepsilon>0$, we present a deterministic polynomial-time $(2+\varepsilon)$-approximation algorithm.
      For a fixed number of machines, we obtain an approximation ratio of $2-1/m+\varepsilon$ by combining dynamic programming with list scheduling.
      For sufficiently many machines, we use a minimum-cost flow to determine a time interval for each job.
      We choose one execution per job and reserve one machine for the jobs we cannot start as planned.

      If the number of machines is part of the input, we show that it is NP-hard to obtain an approximation ratio of $2-\varepsilon$ for any fixed $0<\varepsilon<1$.
      This holds even for identical jobs following Amdahl's law with serial fraction $1/2$ and precedence graphs of height bounded in terms of $\varepsilon$.
\end{abstract}

\section{Introduction}\label{sec:intro}

In the classical problem of scheduling jobs with precedence constraints
on identical machines, each job occupies one machine for a given amount
of time. If we can parallelise the execution of a job, we may be able
to reduce its processing time by assigning more machines to it.
We call a job \emph{moldable} if we can choose the number of machines
before we start the job and have to keep this number fixed during its
execution. Earlier work also calls such jobs \emph{malleable}~\cite{JZ06,JZ12}.
Following the more recent terminology, we use \emph{malleable} for jobs whose number of machines may change during execution.

We study this problem with arbitrary precedence constraints and monotone processing times.

\begin{definition}[Monotone moldable job scheduling with precedence constraints]\label{def:model}
      We are given a set $J=\{1,\ldots,n\}$ of jobs, a directed acyclic
      graph $G=(J,E)$ and $m$ identical machines. For every job $j\in J$
      and $\alpha\in[m]=\{1,\ldots,m\}$ we are given a positive rational
      processing time $t_j(\alpha)$. The \emph{work} of $j$ on $\alpha$ machines is
      $\alpha\,t_j(\alpha)$. For every $j\in J$ and $1\le \alpha<m$ we assume that
      \begin{equation}\label{eq:monotone}
            t_j(\alpha+1)\le t_j(\alpha),\qquad
            \alpha\,t_j(\alpha)\le (\alpha+1)t_j(\alpha+1).
      \end{equation}
      A schedule assigns to each job $j$ a start time $s_j\ge0$ and a set
      of $\alpha_j\in[m]$ machines. Job $j$ occupies these machines throughout
      $[s_j,f_j)$, where $f_j=s_j+t_j(\alpha_j)$. A schedule is feasible if
      each machine executes at most one job at a time and $f_i\le s_j$
      for each $(i,j)\in E$. Our objective is to minimise the makespan
      $\Cmax=\max_{j\in J}f_j$.
\end{definition}

We denote the minimum makespan by $\OPT$. We assume $n\ge1$ and that
the processing times are given explicitly. The machines assigned to a
job need not be consecutive. Hence, it suffices to specify a start
time and a number of machines for each job. If at most $m$ machines
are required at any time, we can consider the jobs in order of their
start times and assign any $\alpha_j$ free machines to job $j$.

If the processing time of each job is independent of the number of machines, we can execute each job on a single machine.
For this special case, Graham's list scheduling algorithm~\cite{Gra66} has an approximation ratio of $2-1/m$. A key observation in its analysis is that whenever a job is ready but has to wait, all machines are busy.
For a moldable job assigned to all $m$ machines, a single busy machine suffices to delay its start.
We can assign fewer machines to this job, but then we may delay all its successors.
Despite this difficulty, we manage to use this idea to show that we can achieve an approximation ratio arbitrarily close to two.

\begin{theorem}\label{thm:main}
      For every fixed $\varepsilon>0$, there is a deterministic
      polynomial-time $(2+\varepsilon)$-approximation algorithm for
      monotone moldable job scheduling with arbitrary precedence constraints.
\end{theorem}

We distinguish two cases depending on the number of machines.
For a small number of machines we use a dynamic program. Given a point in time,
we can easily guess the at most $m$ jobs crossing this point. It is
much more difficult to determine which of the remaining jobs are
scheduled before this point and which are scheduled afterwards.
We show that it suffices to guess a small number of jobs on either side
if we allow ourselves to insert some jobs later by list scheduling.

If $m$ is large, enumerating the jobs crossing a point in time becomes
too expensive. Instead, we determine for each job a time interval in
which we can place several possible executions of the job. We use a
minimum-cost flow to choose the lengths of these intervals. We then
select one execution per job and show that the jobs we cannot start
as planned can be scheduled on a single machine in at most
$\varepsilon\OPT/8$ additional time.

One might ask whether an approximation ratio strictly smaller than two
can also be achieved for an arbitrary number of machines.
Svensson~\cite{Sve11} obtained hardness below two under the Bansal--Khot variant of the Unique Games Conjecture~\cite{BK09}.
Bazzi and Norouzi-Fard~\cite{BN15} introduced a hypothesis on layered graphs and derived the same bound even with preemption.
We adapt their scheduling reduction and prove the property of layered graphs we need using a result of Bonnet~\cite{Bon26} on Uniform Sparsest Cut, which builds on~\cite{OAI26c}.
Our reduction also gives the NP-hardness bound for ordinary unit jobs with or without preemption.

\begin{theorem}\label{thm:hard}
      For every fixed $0<\varepsilon<1$, it is NP-hard to approximate the
      makespan within $2-\varepsilon$ if $m$ is part of the input. This
      holds even if each job has processing time $t_j(\alpha)=(1+1/\alpha)/2$
      and the maximum number of jobs on a path is bounded by a constant
      depending only on $\varepsilon$.
\end{theorem}

This processing time function is given by Amdahl's law~\cite{Amd67}
with serial fraction $1/2$. Its speedup $t_j(1)/t_j(\alpha)=2\alpha/(\alpha+1)$ is
strictly concave, and the work $(\alpha+1)/2$ is a strictly convex function
of the processing time. Thus the hardness bound also applies to jobs
with concave speedup~\cite{JZ12} and to jobs with convex work~\cite{CC13}.

For preemptive malleable jobs, Makarychev and Panigrahi~\cite{MP14}
obtained a $(2+\varepsilon)$-approximation for concave processing
functions.

For independent jobs, Turek, Wolf and Yu~\cite{TWY92} first choose the
number of machines for each job and then schedule the resulting
parallel jobs. For independent monotone jobs, Jansen and Land~\cite{JL18}
give a polynomial-time approximation scheme. Even if each job has to
use consecutive machines, Jansen and Ohnesorge~\cite{JOcontig}
obtain a $(1.4593+\varepsilon)$-approximation in time
$O(nm\log(1/\varepsilon))$. For precedence orders of bounded width,
G\"unther, K\"onig and Megow~\cite{GKM14} give a fully polynomial-time
approximation scheme. The width is the maximum number of pairwise
incomparable jobs. Even for two machines this number can be as large as $n$.

For arbitrary precedence constraints, Lep\`ere, Trystram and
Woeginger~\cite{LTW02} presented a $(3+\sqrt5)$-approximation under
the two monotonicity assumptions in \eqref{eq:monotone}.
Jansen and Zhang~\cite{JZ06} improved the approximation ratio to
$4.730598\ldots$ by refining the rounding and list scheduling steps.
Chen~\cite{Che18} proposed an iterative linear programming approach
and reported a factor of $4.4841$ after two iterations, with bounds
tending to $2+\sqrt2$ as the number of iterations increases.

Several authors have studied additional restrictions on the processing
times. For concave speedup, Jansen and Zhang~\cite{JZ12} gave a
$3.291919\ldots$-approximation. They also showed that concave speedup
implies convexity of work as a function of processing time. Here one
keeps the smallest allocation for each distinct processing time and
requires the piecewise-linear interpolation of the remaining points
to be convex. Chen and Chu~\cite{CC13} obtained a $(2+\sqrt2)$-approximation
for this model. Chen~\cite{Che26a,Che26b} subsequently improved
the guarantees for convex work and concave speedup.
Jansen and Ohnesorge~\cite{JO26} obtained a $2.8027$-approximation
for convex work. Monotonicity alone does not imply this property.

Our dynamic program is related to algorithms for scheduling unit jobs
on a fixed number of machines. Levey and Rothvoss~\cite{LR16},
Garg~\cite{Gar18} and Li~\cite{Li21} used recursive decompositions
of the time horizon. Exact polynomial-time algorithms were subsequently
given for three machines~\cite{OAI26s} and for any fixed number of
machines~\cite{Jan26a,Jan26b}. In our setting, both the processing
times and the number of machines used by a job depend on our choices.

In \cref{sec:algorithm} we present both cases of our algorithm,
including a new minimum-cost flow construction for many machines.
We prove \cref{thm:hard} in Appendix~\ref{sec:lower}.

\section{The Algorithm}\label{sec:algorithm}

We write $i\prec j$ if there is a directed path from $i$ to $j$ in $G$.
A \emph{chain} is a set of pairwise comparable jobs. If we consider only
a subset of the jobs, we keep the order induced by $G$. For example, if
$i\prec j\prec k$ and we remove $j$, we still require $i$ to finish
before $k$ starts.

For a given assignment of $\alpha_j$ machines to each job $j$, let $W$ be
the total work and let $L$ be the sum of the processing times on a
longest chain. Clearly, any schedule using this assignment has length
at least $\max\{W/m,L\}$. In particular, if we use the assignment of an
optimal schedule, we have
\[
      W=\sum_{j\in J}\alpha_jt_j(\alpha_j)\le m\OPT,\qquad
      L=\max_{C\text{ chain}}\sum_{j\in C}t_j(\alpha_j)\le\OPT.
\]

We may assume $0<\varepsilon\le1$. Set
\[
      k=\lceil 8/\varepsilon\rceil,\qquad
      M(k)=4k^3\lceil\log_2(2k)\rceil .
\]
If $m<M(k)$, we apply the algorithm of \cref{sec:fixed} with $\delta=8/k$.
Otherwise we use the algorithm of \cref{sec:many}. Note that the
threshold depends only on $\varepsilon$. In particular, we make no
assumption on the number of machines relative to the number of jobs.

\subsection{Few Machines}\label{sec:fixed}

Consider an optimum schedule and cut it at some point in time $c$ at
which no job starts or finishes. At most $m$ jobs are executed at $c$.
Hence, for a fixed number of machines, we can easily enumerate all
possibilities for the set of these jobs. If we also knew which jobs
finish before $c$ and which jobs start after $c$, we could consider
the two resulting time intervals separately. Unfortunately, even if
no job is executed at $c$, there may be exponentially many ways to
partition the jobs between these two intervals.

Our idea is to remove some jobs from either side of the cut and to
remember only that we want to insert them at time $c$. We first
analyse the increase in makespan due to these insertions. This tells
us which jobs we can afford to remove from an optimal schedule.
We then show how to describe the jobs remaining on either side by
a bounded number of jobs. Finally, we use these descriptions as the
states of a dynamic program to find a schedule without knowing the
optimal one.

\begin{theorem}\label{thm:fixed}
      For any rational $0<\delta\le1$, we can deterministically compute
      a schedule of makespan at most $(2-1/m+\delta)\OPT$ in time
      $(nm/\delta)^{O(m/\delta)}\operatorname{poly}(|I|)$, where $|I|$
      is the input length.
\end{theorem}

When we insert a removed job, we execute it on a single machine. For a set $S$
of jobs, we therefore define
\[
      \wt(S)=\sum_{j\in S}t_j(1),\qquad
      \htp(S)=\max\{\wt(C):C\subseteq S\text{ is a chain}\},
\]
where $\htp(\varnothing)=0$.
Thus, $\wt(S)$ is the minimum work required to execute the jobs in $S$ and $\htp(S)$ is the length of a longest chain in $S$ if each job is assigned one machine.
We have
\begin{equation}\label{eq:work}
      \wt(J)/m\le\OPT\le\wt(J).
\end{equation}
The lower bound follows from work monotonicity.
For the upper bound, we take a topological ordering of \emph{all} jobs and execute them one after the other on the same machine.
This takes exactly $\wt(J)$ time.

For a removed job, we keep its position relative to its predecessors
and successors by temporarily setting its processing time to zero.
We call the resulting assignment a \emph{timetable}.

\begin{definition}[Timetable]\label{def:tt}
      A timetable of horizon $H$ assigns each job either a \emph{retained
            execution} $[s_j,f_j)$ at allocation $\alpha_j\in[m]$ with
      $f_j-s_j\ge t_j(\alpha_j)$, or a \emph{label} $s_j=f_j$ requiring no
      machines. All endpoints are in $[0,H]$. Retained executions must
      satisfy the capacity constraint, and $f_i\le s_j$ must hold for
      every $i\prec j$, including labelled jobs.
\end{definition}

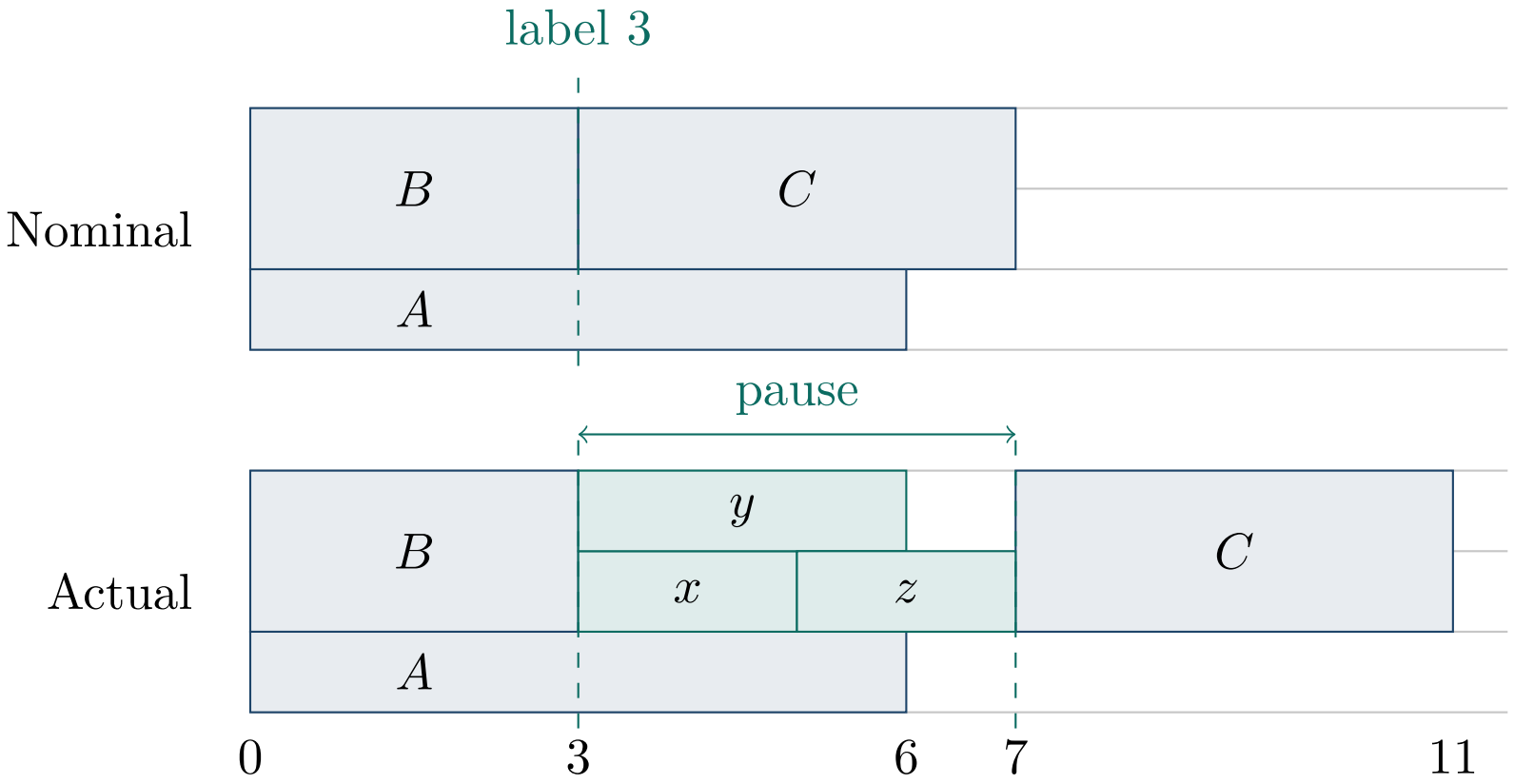
\begin{figure}[htbp]
      \centering
      \begin{tikzpicture}[x=0.76cm,y=0.56cm,font=\small]
            \tikzset{kept/.style={draw=deepblue,fill=deepblue!10},
                  added/.style={draw=deepteal,fill=deepteal!13}}
            \foreach \y/\name in {4.5/Nominal,0/Actual}{
                        \node[anchor=east] at (-.35,\y+1.5) {\name};
                        \foreach \i in {0,1,2,3} \draw[gray!45] (0,\y+\i)--(11.5,\y+\i);
                  }
            \foreach \y in {0,4.5}{
                        \draw[kept] (0,\y) rectangle (6,\y+1);
                        \node at (1.5,\y+.5) {$A$};
                        \draw[kept] (0,\y+1) rectangle (3,\y+3) node[midway] {$B$};
                  }
            \draw[kept] (3,5.5) rectangle (7,7.5) node[midway] {$C$};
            \draw[kept] (7,1) rectangle (11,3) node[midway] {$C$};
            \draw[added] (3,1) rectangle (5,2) node[midway] {$x$};
            \draw[added] (3,2) rectangle (6,3) node[midway] {$y$};
            \draw[added] (5,1) rectangle (7,2) node[midway] {$z$};
            \draw[dashed,deepteal] (3,4.3)--(3,8.05) node[above] {label $3$};
            \draw[dashed,deepteal] (3,-.2)--(3,3.55);
            \draw[dashed,deepteal] (7,-.2)--(7,3.55);
            \draw[<->,deepteal] (3,3.45)--node[above]{pause} (7,3.45);
            \foreach \x in {0,3,6,7,11} \node[below] at (\x,-.12) {$\x$};
      \end{tikzpicture}
      \caption{Insertion on three machines. The jobs $x,y,z$ have label
            $3$ and $x\prec z$. Job $A$ continues through the pause and finishes
            before the nominal clock resumes. Job $C$ starts when the inserted
            group is complete.}
      \label{fig:insert}
\end{figure}

Suppose we have a timetable of horizon $H$ and we want to reconstruct a feasible schedule.
Let $R$ denote the set of retained jobs and let $O_a$ be the set of jobs
with label $a$. When we reach time $a$, we postpone starting any further
retained jobs until all jobs in $O_a$ have finished. Jobs already
running continue their execution, as illustrated in \cref{fig:insert}.
Whenever a machine becomes available, we use it to start a ready job
of $O_a$. Thus, we can apply Graham's list scheduling argument to each
set $O_a$ separately. To this end, we denote the total work and the sum
of the lengths of the resulting longest chains by
\begin{equation}\label{eq:WD}
      W=\sum_{j\in R}\alpha_jt_j(\alpha_j)+\sum_a\wt(O_a),
      \qquad D=\sum_a\htp(O_a),
\end{equation}
respectively, where the sums range over the distinct labels. For a
retained job we count only its actual work, even if we have reserved
a longer interval for it in the timetable.

\begin{lemma}[Insertion]\label{lem:insert}
      A timetable can be converted in polynomial time into a feasible
      schedule of makespan at most
      \begin{equation}\label{eq:insert}
            W/m+(1-1/m)(H+D).
      \end{equation}
\end{lemma}
\begin{proof}
      Given a timetable, we first schedule all retained jobs at their retained starting times.
      We call this partial schedule the \emph{nominal schedule} and its starting times the \emph{nominal starting times}.

      Process all distinct labels in increasing order.
      Let $a$ be the current label.
      At a nominal time $a$, we first account for the retained jobs finishing at $a$.
      We pause the nominal clock and schedule the jobs in $O_a$ by list scheduling.
      More precisely, whenever a machine is free and a job $j\in O_a$ is ready, we start $j$ on this machine for $t_j(1)$ time units.
      During this pause, retained jobs continue running and we may use their machines as soon as they finish.
      Once all jobs in $O_a$ have finished, we start the retained jobs with nominal start time $a$ on their assigned machines and resume the nominal clock.

      Between two events, we advance the nominal clock at unit speed as long as a retained job is running.
      If all running jobs have finished, we skip directly to the next event.
      Consequently, while a retained job is running, at least as much real time passes as nominal time.
      Thus, every retained job has finished by the time we reach its nominal completion time, and its machines are available for the next job assigned to them.
      For the same reason, all predecessors of jobs in $O_a$ outside $O_a$ have finished when the pause begins.
      The list schedule respects the precedences within $O_a$, and processing the events in the above order respects all remaining precedences.

      It remains to bound the makespan.
      Let $I$ be the total idle time summed over all machines.
      Since $m\Cmax=W+I$, it suffices to show that $I\le(m-1)(H+D)$.
      Outside the pauses, at least one machine is busy whenever real time passes.
      As the nominal clock advances by at most $H$, this accounts for at most $(m-1)H$ units of idle time.

      Consider now the pause at label $a$. Starting with a job of $O_a$
      that finishes last, repeatedly choose a predecessor in $O_a$
      that finishes last among all such predecessors. This gives a
      chain $C$ of length at most $\htp(O_a)$.
      Before the first job of this chain $C$ starts and between any two consecutive jobs of $C$, the
      next job of $C$ is ready. By list scheduling, all machines
      must be busy during these times.
      Hence, idle time can only occur while a job of $C$ is
      running and amounts to at most $(m-1)\htp(O_a)$~\cite{Gra66}.
      Summing over all labels yields the desired bound.
\end{proof}

To obtain the guarantee of \cref{thm:fixed} from \cref{lem:insert}, we need to bound $H$ and $D$ in terms of $\OPT$.
Assuming $W\le m\OPT$, it therefore suffices to achieve
\[
      H\le(1+\delta/2)\OPT
      \qquad\text{and}\qquad
      D\le(\delta/2)\OPT .
\]

We first bound the increase due to rounding.
Let $W_1=\wt(J)$ and $\tau=\delta W_1/(2mn)$.
Consider an optimum schedule and partition $[0,\OPT]$ at the start times of all jobs.
Round the length of each of the resulting intervals up to a multiple of $\tau$, shifting all subsequent jobs accordingly.
We can now round each processing time up to a multiple of $\tau$ without violating feasibility, since the time between any two start times is a multiple of $\tau$ and has not decreased.
The same holds for the time between any start time and the end of the schedule.
As there are at most $n$ intervals, the resulting makespan satisfies
\begin{equation}\label{eq:rounded}
      H\le\OPT+n\tau\le(1+\delta/2)\OPT.
\end{equation}
We call this schedule the \emph{comparison schedule}.
In the following, $t_j(1)$ denotes the original processing time of job $j$ on one machine.

We next consider which jobs we may remove at a cut $c$ of the
comparison schedule.
If we retain a job that finishes before $c$, we must also retain all its predecessors before $c$.
Consequently, a small set of jobs $F$ can specify a much larger set of jobs.
For $F\subseteq J$, let $\Pred(F)$ and $\Succ(F)$ denote the strict predecessors and successors, respectively, of at least one job in $F$.
We write
\[
      {\downarrow F}=F\cup\Pred(F)
      \qquad\text{and}\qquad
      {\uparrow F}=F\cup\Succ(F).
\]
We call a set containing all predecessors of its jobs a \emph{down-set} and define an \emph{up-set} analogously.
Thus, if we execute the jobs in $F$ before the cut, we need to execute the whole set $\downarrow F$ before the cut.
Only jobs outside this set can still be removed.

To describe the jobs finishing before the cut, we could choose $F$ to
consist of all maximal jobs among them. However, if the jobs are independent,
we would have to include every one of them in $F$. In this case, we
could instead remove all of them at the cost of only the largest
one-machine processing time. The following lemma generalises this
observation. It allows us to keep at most $2K$ jobs in the description
and bounds the longest chain among the jobs we remove. We will choose
$K$ after bounding the sum of these chain lengths over all cuts.

\begin{lemma}\label{lem:peel}
      Let $K$ be a positive integer and $b>0$. Suppose at most $K$
      jobs in $S\subseteq J$ have $t_j(1)>b$. There is an $F\subseteq S$
      of size at most $2K$ such that
      \begin{equation}\label{eq:peel}
            \htp(O)\le b+\wt(O)/K,\qquad O=S\setminus{\uparrow F}.
      \end{equation}
      The same statement holds for $O=S\setminus{\downarrow F}$.
\end{lemma}
\begin{proof}
      Schedule the jobs of $S$ on an unlimited number of machines,
      using one machine per job. Start each job as soon as all its
      predecessors in $S$ have finished. Let $d$ be the first time
      at which at most $2K$ jobs are running and let $F$ be the set
      of jobs running at $d$.

      We claim that $O=S\setminus{\uparrow F}$ consists precisely of the jobs that have finished by time $d$.
      Indeed, every job that is still waiting at time $d$ has an unfinished predecessor in $S$.
      Following such predecessors, we eventually reach a running job.
      Conversely, every successor of a running job is still waiting.

      Since the jobs of a chain run one after the other, we have $\htp(O)\le d$.
      If $d\le b$, this proves \eqref{eq:peel}.
      Otherwise if $d>b$, consider any time $v\in[0,d-b)$.
      By the choice of $d$, more than $2K$ jobs are running at $v$.
      Since at most $K$ jobs in the entire set $S$ have processing time greater than $b$, at least $K$ of the jobs running at $v$ have processing time at most $b$.
      Each of these jobs finishes by $v+b<d$ and hence belongs to $O$.
      Thus at least $K$ machines work on jobs of $O$ throughout $[0,d-b)$.
      It follows that
      \[
            K(d-b)\le\wt(O)
            \qquad\text{and hence}\qquad
            \htp(O)\le d\le b+\wt(O)/K .
      \]
      The assertion for $O=S\setminus{\downarrow F}$ follows by a symmetric argument when reversing the precedence order.
\end{proof}

\begin{figure}[htbp]
      \centering
      \begin{tikzpicture}[x=1.48cm,y=.68cm,font=\small]
            \foreach \row/\job in {2/a,1/b,0/c}{
                        \foreach \i in {0,1,2}{
                                    \pgfmathtruncatemacro{\idx}{\i+1}
                                    \draw[draw=deepteal,fill=deepteal!11]
                                    (\i,\row) rectangle ++(1,1)
                                          node[midway] {$\job_{\idx}$};
                              }
                  }
            \draw[draw=deepblue,fill=deepblue!21] (3,0) rectangle (4,1)
                  node[midway] {$c_4$};
            \draw[draw=deepblue,fill=deepblue!5] (4,0) rectangle (5,1)
                  node[midway] {$c_5$};
            \node[anchor=east] at (-.2,2.5) {$a_1\prec a_2\prec a_3$};
            \node[anchor=east] at (-.2,1.5) {$b_1\prec b_2\prec b_3$};
            \node[anchor=east] at (-.2,.5) {$c_1\prec c_2\prec c_3\prec c_4\prec c_5$};
            \draw[deepblue,dashed,thick] (3,-.25)--(3,3.35)
            node[above] {$d=3$};
            \draw[->,>=stealth] (0,-.18)--(5.4,-.18) node[right] {time};
            \foreach \i in {0,...,5} \node[below] at (\i,-.2) {$\i$};
      \end{tikzpicture}
      \caption{Three disjoint chains of unit jobs. For $K=1$, the
            first time at which at most two jobs are running is $d=3$.
            Then $F=\{c_4\}$ and $S\cap{\uparrow F}=\{c_4,c_5\}$.
            The nine jobs in $O$ have finished by time three and
            $\htp(O)=3$.}
      \label{fig:peel}
\end{figure}
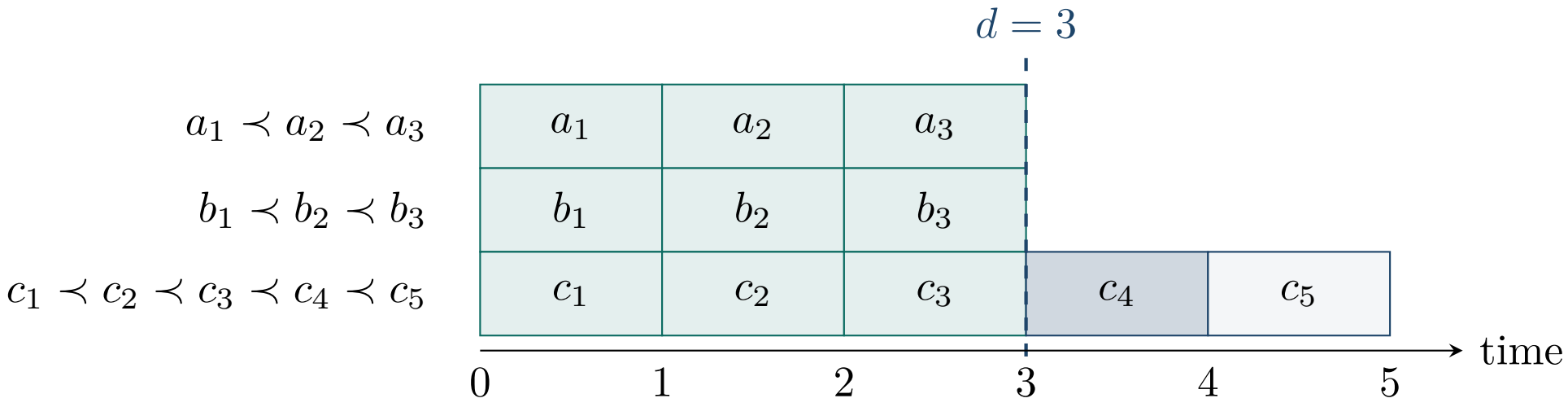

So far we have considered a single cut. We now want to apply
\cref{lem:peel} on both sides of the cut and repeat this procedure
recursively on the remaining jobs. Each time we apply the lemma we
pay $b+\wt(O)/K$ towards our bound on $D$. The terms $\wt(O)/K$
sum to at most $\wt(J)/K$, since each job is removed at most once.

Instead of recursively cutting the intervals in half, we use the $2K$ jobs with largest one-machine processing times to determine both the position of the cut and the value of $b$.
We set $b$ to the smallest one-machine processing time among these jobs.
For \cref{lem:peel} to apply on either side, it suffices to leave at most $K$ of the selected jobs on each side. We achieve this
by cutting at a median of their start times.
More precisely, we use the point $a_j=s_j+\tau/2$ for job $j$.
This point lies strictly inside the rounded execution of $j$, and no job starts or finishes
there due to the rounding.

We use these cuts to construct a timetable recursively from the
comparison schedule. The root of the recursion tree contains the
interval $[0,H]$ and all jobs.
A node consists of an interval $[l,r]$ and a set $U$ of undecided jobs
executed entirely inside $[l,r]$ in the comparison schedule. If
$|U|<2K$, retain all these jobs at their comparison starts and allocations.
Otherwise we proceed as follows.

\begin{enumerate}[label=\textnormal{(\roman*)},leftmargin=*,itemsep=4pt]
      \item Select the $2K$ jobs in $U$ with largest $t_j(1)$, breaking
            ties by index. At node $v$, let $b_v$ be the smallest
            one-machine processing time among the selected jobs.
            Let $s$ be the $(K+1)$st smallest start time among the
            selected jobs and set $c=s+\tau/2$. Thus $l<c<r$. Partition $U$ into
            \[
                  L=\{j\in U:f_j<c\},\quad R=\{j\in U:s_j>c\},\quad
                  X=\{j\in U:s_j<c<f_j\}.
            \]
            Retain $X$ at their starts and allocations in the comparison schedule.

      \item Let $E_c$ consist of $X$ and the jobs retained at ancestor
            cuts whose executions also cross $c$. The sets
            \[
                  P=U\cap\Pred(E_c)\subseteq L,\qquad
                  Q=U\cap\Succ(E_c)\subseteq R
            \]
            must remain on their respective sides of the cut.

      \item At most $K$ selected jobs belong to either side.
            Indeed, every selected job in $L$ has $s_j+\tau/2<c$, and every one in $R$ has $s_j+\tau/2>c$. Jobs with $s_j+\tau/2=c$ cross the cut.
            Since every job $j\in U$ with $t_j(1)>b_v$ is selected,
            each of $L$ and $R$ contains at most $K$ such jobs.
            Apply \cref{lem:peel} with $b=b_v$ to $R\setminus Q$
            to obtain $F^+$. Apply it with the order reversed to
            $L\setminus P$ to obtain $F^-$.
            Recurse on $[l,c]$ and $[c,r]$ with
            \begin{equation}\label{eq:children}
                  U_L=P\cup(L\cap{\downarrow F^-}),\qquad
                  U_R=Q\cup(R\cap{\uparrow F^+}).
            \end{equation}
            Give all jobs of $O_c=(L\setminus U_L)\cup(R\setminus U_R)$
            the label $c$.
\end{enumerate}

At least the job defining the median belongs to $X$, so the recursion
terminates. Note that $U_L$ is a down-set in $U$ and $U_R$ is an up-set
in $U$. Moreover, the jobs given label $c$ are incomparable with all
jobs crossing $c$, since we excluded $P$ and $Q$ before applying
\cref{lem:peel}. We will use these properties to prove feasibility
when combining the solutions of the two subproblems.

\begin{lemma}\label{lem:charge}
      Let $V$ be the set of internal nodes of the recursion tree.
      For each $v\in V$, let $b_v$ be the smallest one-machine processing
      time among the $2K$ jobs selected at $v$. Let $D$ be the sum of the
      longest chain lengths of the labelled sets. Then
      \[
            \sum_{v\in V} b_v\le \wt(J)/K,
            \qquad D\le 3\wt(J)/K.
      \]
\end{lemma}
\begin{proof}
      Order all jobs by nonincreasing $t_j(1)$, breaking ties by index
      as in the construction. At each internal node $v$, consider
      the jobs in positions $K+1,\ldots,2K$ in this order restricted
      to $U$. Each of these $K$ jobs satisfies $t_j(1)\ge b_v$.

      We claim that no job is counted twice. To see this, consider
      one of the children of $v$. It contains at most $K$ of the
      first $2K$ jobs of $v$. Those that it contains are therefore
      among its first $K$ jobs. As we pass to a smaller set, the
      position of a job in the order can only decrease. Consequently,
      none of these jobs can be counted at this child or at any of
      its descendants. The two children have disjoint job sets, so
      this proves the claim. Summing over the internal nodes gives
      $K\sum_v b_v\le\wt(J)$.

      It remains to bound $D$.
      Any chain in $O_c$ consists of jobs finishing before the cut
      followed by jobs starting after the cut. Either part may be empty.
      The two parts lie in $(L\setminus P)\setminus{\downarrow F^-}$ and $(R\setminus Q)\setminus{\uparrow F^+}$, respectively.
      Applying \cref{lem:peel} to each side gives
      \[
            \htp(O_c)\le 2b_v+\wt(O_c)/K .
      \]
      Since we excluded $P$ and $Q$ before applying \cref{lem:peel}, only jobs that receive the label $c$ contribute to the last term.
      The cuts are distinct and the labelled sets are disjoint.
      Summing proves the second bound.
\end{proof}

Since $W_1=\wt(J)\le m\OPT$, \cref{lem:charge} now tells us how large
$K$ has to be. We set
\begin{equation}\label{eq:grid}
      K=\left\lceil\frac{6m}{\delta}\right\rceil,
      \qquad\text{giving}\qquad
      D\le\frac{3W_1}{K}\le\frac{\delta W_1}{2m}\le\frac{\delta}{2}\OPT .
\end{equation}
Thus, the cuts of the comparison schedule meet both of the desired
bounds. It remains to find a timetable with the same guarantee without
knowing an optimum schedule.

To determine which jobs belong to a subproblem, a dynamic program
could store all the choices we made on the path from the root to
the current interval. Even though we store
only $O(K+m)$ jobs per cut, the number of cuts on this path need not be
bounded in terms of $m$ and $\delta$. We show that we can determine the
jobs in an interval $[l,r]$ from the information at $l$ and $r$ alone.

At each cut $c$ we store the crossing executions $E_c$ and the two
sets $F_c^-=F^-$ and $F_c^+=F^+$ of at most $2K$ job indices each.
For each crossing execution we record the job, its start and its
allocation, which also determine its rounded completion time.
Using the \emph{whole} input order, we define
\begin{equation}\label{eq:cones}
      B_c^-={\downarrow F_c^-}\cup\Pred(E_c),\qquad
      B_c^+={\uparrow F_c^+}\cup\Succ(E_c).
\end{equation}
Here we identify a set of execution records with the corresponding jobs.
Crossing jobs contribute only their strict predecessors or successors,
whereas $F_c^-$ and $F_c^+$ contribute themselves as well. In the
comparison schedule, every member of $B_c^-$ finishes before $c$ and
every member of $B_c^+$ starts after $c$.
In particular $B_c^-, E_c, B_c^+$ are pairwise disjoint.
At the two outer endpoints of the schedule put $B_0^+=B_H^-=J$ and $E_0=E_H=\varnothing$.

\begin{lemma}[Two Boundaries Suffice]\label{lem:recover}
      At every node $[l,r]$ the comparison construction has
      \begin{equation}\label{eq:recover}
            U=B_l^+\cap B_r^- .
      \end{equation}
      In particular, replacing $r$ by $c$ gives the set $U_L$ and
      replacing $l$ by $c$ gives the set $U_R$ of \eqref{eq:children}.
\end{lemma}
\begin{proof}
      The assertion holds at the root. Suppose it holds for $[l,r]$
      and consider the child for $[l,c]$. By \eqref{eq:children}, we have
      \[
            U_L=U\cap B_c^-=B_l^+\cap B_r^-\cap B_c^-.
      \]
      Hence, it suffices to show that
      \[
            B_l^+\cap B_c^-\subseteq B_r^-.
      \]

      Since $F_c^-\subseteq U\subseteq B_r^-$ and $B_r^-$ is a
      down-set, we have $\downarrow F_c^-\subseteq B_r^-$.
      It remains to consider the predecessors of jobs in $E_c$.

      Every job crossing $c$ is either selected at the current
      cut or crosses at least one endpoint of $[l,r]$. Thus,
      \[
            E_c\subseteq X\cup E_l\cup E_r.
      \]
      Since $X\subseteq U\subseteq B_r^-$, all predecessors of
      jobs in $X$ belong to $B_r^-$. The same holds for the
      predecessors of jobs in $E_r$ by definition of $B_r^-$.
      Finally, no predecessor of a job in $E_l$ can belong to
      $B_l^+$, since $B_l^+$ is an up-set and
      $B_l^+\cap E_l=\varnothing$.

      This proves the assertion for $[l,c]$.
      The assertion for $[c,r]$ follows symmetrically.
\end{proof}

We use \cref{lem:recover} to define the states of our dynamic program
in terms of the two endpoints of each interval. By \eqref{eq:work}
and \eqref{eq:rounded}, it suffices to try horizons $H=N\tau$ with
$1\le N\le\lceil W_1/\tau\rceil+n$. For each horizon we allow starts at
multiples of $\tau$ and cuts at points $(i+1/2)\tau$ for integers $i$.
The state for an interval $[l,r]$ consists of its endpoints, the sets
$F_l^+$ and $F_r^-$ of at most $2K$ job indices each and the lists
$E_l$ and $E_r$ of at most $m$ crossing executions each. From these
we compute $B_l^+,B_r^-$ and $U$ by \eqref{eq:cones} and
\eqref{eq:recover}.

Multiplying the makespan bound of \cref{lem:insert} by $m$ gives
$W+(m-1)D+(m-1)H$. As $H$ is fixed, we minimise the contribution
of the jobs in $U$ to $W+(m-1)D$. Each of these jobs receives either
a rounded execution contained in $[l,r]$ or a label strictly inside
$[l,r]$. We count the work of a crossing job only in the interval in
which we first choose its execution.

Whenever we fix executions, we check that their allocations and grid
times are valid, that their rounded executions lie within the horizon
and that they satisfy the capacity and precedence constraints among
themselves. If the same job occurs in both lists, its records have to
agree and we count it only once. Among these executions, the list for
each endpoint has to contain precisely the ones crossing this endpoint.
We further require $B_l^+\cap E_l=B_r^-\cap E_r=\varnothing$. We
discard choices failing any of these tests and assign value $+\infty$
to a state for which no choice remains.

If $|U|<2K$, we enumerate all start times and allocations of the jobs
in $U$, retaining all of them. Each rounded execution must lie in
$[l,r]$. We check the resulting executions together with the boundary
records and minimise
$\sum_{j\in U}\alpha_jt_j(\alpha_j)$ over all feasible choices.

Otherwise, we try each cut $l<c<r$ and enumerate the following choices
for the new boundary.
\begin{enumerate}[label=\textnormal{(\roman*)},leftmargin=*,itemsep=3pt]
      \item Choose a nonempty set $X\subseteq U$ of at most $m$ jobs,
            and grid starts and allocations giving executions contained in
            $[l,r]$ and crossing $c$. Form $E_c$ from $X$ and exactly those
            executions of $E_l\cup E_r$ that cross $c$. Apply the validity
            tests to all fixed executions.
      \item Choose $F_c^-,F_c^+\subseteq U\setminus X$ of size at most
            $2K$ each. Form $B_c^-,B_c^+$ by \eqref{eq:cones}. Require
            $B_c^-,E_c,B_c^+$ to be pairwise disjoint.
      \item Pass the new boundary to both children. Check that the job sets satisfy
            \[
                  U_L=B_l^+\cap B_c^-=U\cap B_c^-,\qquad
                  U_R=B_c^+\cap B_r^-=U\cap B_c^+,
            \]
            as in \cref{lem:recover}. Give the remaining jobs
            $O_c=U\setminus(X\cup U_L\cup U_R)$ label $c$.
\end{enumerate}
Writing $V_L,V_R$ for the child values, minimise
\begin{equation}\label{eq:rec}
      V_L+V_R+\sum_{j\in X}\alpha_jt_j(\alpha_j)+\wt(O_c)+(m-1)\htp(O_c).
\end{equation}
Notice that we do not need to determine whether $c$ is a median.
The choice of the median and the application of \cref{lem:peel} only
serve to show that one of the enumerated choices is sufficiently good.
We next show that every choice accepted by the dynamic program yields
a feasible timetable when combined with the solutions of its children.

\begin{lemma}\label{lem:compose}
      Each finite root value is attained by a feasible timetable with that value of $W+(m-1)D$.
\end{lemma}
\begin{proof}
      We show by induction that every state of finite value admits a feasible timetable for the jobs in $U$ together with the boundary executions in $E_l\cup E_r$.
      Moreover, the value of the state equals the contribution of the jobs in $U$ to $W+(m-1)D$.

      At a leaf, both assertions follow directly from the enumeration and the feasibility tests.

      Consider an interval $[l,r]$ with cut $c$ and a choice
      attaining the minimum in \eqref{eq:rec}.
      By construction, $U_L,X,O_c$ and $U_R$ partition $U$.
      By induction, both children admit feasible timetables.
      We combine these timetables and assign the label $c$ to
      all jobs in $O_c$.

      Since both children agree on the executions in $E_c$,
      every job crossing $c$ has the same start time and
      allocation in both timetables. Moreover, every fixed
      execution is passed to each child whose interior it meets.
      Hence, the capacity constraint is satisfied throughout
      $[l,r]$.

      We next verify the precedence constraints.
      Since $U_L$ is a down-set in $U$ and $U_R$ is an up-set
      in $U$, all precedence constraints between $U_L$, $O_c$
      and $U_R$ respect their time order. Within $O_c$, all
      jobs have start and completion time $c$.

      By \eqref{eq:cones}, every predecessor in $U$ of a job
      in $E_c$ belongs to $U_L$ and every successor in $U$
      belongs to $U_R$. Hence, no job in $O_c$ is comparable
      with a job in $E_c$. All remaining precedence constraints
      involving jobs in $E_c$ are satisfied by induction.

      It remains to consider the boundary executions that do
      not cross $c$. Let $i\in E_l\setminus E_c$.
      Since $U\subseteq B_l^+$ and $B_l^+$ is an up-set
      disjoint from $E_l$, no job in $U$ can precede $i$.
      Moreover, $i$ finishes before $c$ and therefore before
      every job in $O_c\cup U_R$ starts. The precedence
      constraints between $i$ and the jobs in $U_L$ are
      satisfied by induction. The argument for
      $i\in E_r\setminus E_c$ is symmetric.
      The precedence constraints among the boundary executions
      have already been checked by the feasibility tests.

      Finally, by induction, $V_L$ and $V_R$ account for the
      contributions of the jobs in $U_L$ and $U_R$, respectively.
      The jobs in $X$ contribute their actual work and the jobs
      in $O_c$ contribute $\wt(O_c)+(m-1)\htp(O_c)$.
      Since all cuts are distinct, no other job receives the
      label $c$. Thus, \eqref{eq:rec} gives precisely the
      contribution of the jobs in $U$ to $W+(m-1)D$.

      At the root, we have $U=J$ and $E_0=E_H=\varnothing$,
      which proves the assertion.
\end{proof}

\begin{proof}[Proof of \cref{thm:fixed}]
      For each horizon $H$, let $V_H$ be the value of the root state.
      We choose a horizon minimising
      $V_H+(m-1)H$ and reconstruct the corresponding timetable.
      By \cref{lem:compose}, this timetable satisfies
      $W+(m-1)D=V_H$. Applying \cref{lem:insert} gives a schedule
      of makespan
      \[
            \Cmax\le\frac{1}{m}\min_H\{V_H+(m-1)H\}.
      \]

      Let $H^\star,W^\star$ and $D^\star$ be the corresponding quantities for
      the timetable obtained from the comparison schedule. By
      \eqref{eq:work} and \eqref{eq:rounded}, the algorithm considers
      the horizon $H^\star$. At each cut, the retained executions pass
      the feasibility tests and \cref{lem:recover} ensures that the
      two child states describe exactly the job sets of our
      construction. Thus,
      \[
            V_{H^\star}\le W^\star+(m-1)D^\star.
      \]
      The retained jobs keep their optimal allocations and we count
      their actual processing times. For each labelled job we count
      only its work on one machine. By work monotonicity,
      $W^\star\le m\OPT$. Combining \eqref{eq:rounded} and \eqref{eq:grid}
      gives $H^\star+D^\star\le(1+\delta)\OPT$. Hence,
      \begin{align*}
            \Cmax & \le \frac{V_{H^\star}+(m-1)H^\star}{m}                        \\
                  & \le \frac{W^\star}{m}+\left(1-\frac1m\right)(H^\star+D^\star) \\
                  & \le \OPT+\left(1-\frac1m\right)(1+\delta)\OPT                 \\
                  & \le (2-1/m+\delta)\OPT .
      \end{align*}

      Finally, there are $O(mn/\delta)$ grid points and possible
      horizons. We can describe a state and each choice in a transition
      by $O(K+m)$ job indices, grid positions and allocations. The same
      bound holds for the choices at a leaf. Thus, both the number of
      states and the number of choices per state are bounded by
      $(nm/\delta)^{O(K+m)}$. We process the states in increasing order
      of interval length. Each test, including the computation of
      $\htp(O_c)$, takes polynomial time. Each finite value is a sum
      of polynomially many rationals of polynomial encoding length.
      Since $K=\lceil6m/\delta\rceil$, the running time is
      \[
            (nm/\delta)^{O(m/\delta)}\operatorname{poly}(|I|).\qedhere
      \]
\end{proof}

\subsection{Many Machines}\label{sec:many}

We now present our algorithm for the case $m\ge M(k)$.
We first propose a start time and the number of machines for each job.
These choices respect all precedence constraints, but the jobs may require more than $m$ machines at the same time.

We keep one machine in reserve and consider the jobs in order of
their proposed start times. We try to start each job as planned on
the other $m-1$ machines. If a job $j$ does not fit, we run it on the
reserved machine and delay subsequent starts by $t_j(1)$. The key
is to choose the start times so that the total delay is at most
$\OPT/k$.

We use a minimum-cost flow to assign each job a time interval, its \emph{window}.
If $i\prec j$, the window of $i$ ends no later than the start of the window of $j$.
Hence, to satisfy all precedence constraints, it suffices to place each execution entirely within its window.

For example, consider a job that takes two time units on six machines.
Within the window $[0,6)$ we propose three possible executions, $[0,2)$, $[2,4)$ and $[4,6)$.
Choose one of these \emph{proposals} uniformly at random.
Only the second proposal covers time three, so the job requests six machines at that time with probability $1/3$ and none otherwise.
Its expected demand at time three is $(0+6+0)/3=2$ machines.

In general, we fix the number of machines for each job and place one or more disjoint proposals in its window.
For the analysis, we choose one proposal per job uniformly at random, independently of the other jobs.
We show that the expected total delay is at most $\OPT/k$ and use the same calculation to choose the starts deterministically, one job at a time.

\begin{theorem}\label{thm:many}
      Let $k\ge8$ be an integer and $m\ge M(k)$.
      In time polynomial in the input length and $k$, we can deterministically compute a schedule of makespan at most
      \[
            \left(1+\frac{1+1/k}{1-3/k}+\frac1k\right)\OPT .
      \]
\end{theorem}

The first two terms bound the time up to the end of the last window.
The last term pays for the jobs we execute on the reserved machine.

We first describe the construction for a single job $j$ with a given
\emph{budget} $v>0$. The budget bounds the expected number of machines
requested by $j$ at any point in time. We set $c=1+1/k$ and give $j$
a window of length
\begin{equation}\label{eq:windowlength}
      g_j(v)=\min_{\alpha\in[m]}\left\{t_j(\alpha)+c\,\frac{\alpha\,t_j(\alpha)}v\right\}.
\end{equation}
Let $\alpha$ attain the minimum in \eqref{eq:windowlength} and set
\[
      D=\left\lceil\frac{\min\{\alpha,k\}}v\right\rceil,\qquad
      r=\min\{\alpha,\lfloor Dv\rfloor\}.
\]
We place $D$ consecutive proposals at the start of the window, each
lasting $t_j(r)$ on $r$ machines.

\begin{lemma}\label{lem:choices}
      For every job $j$ and budget $v>0$, the proposals fit in the
      window of $j$ and satisfy
      \[
            D\le\lceil k/v\rceil,\qquad \frac rD\le v,\qquad
            r-\frac rD<k .
      \]
\end{lemma}
\begin{proof}
      By definition, $D\le\lceil k/v\rceil$ and
      $(D-1)v<\min\{\alpha,k\}\le Dv$. Thus $\min\{\alpha,k\}\le r\le \alpha$,
      $r/D\le v$ and $r-r/D\le(D-1)v<k$.

      It remains to show that all proposals fit in the window, i.e., $D t_j(r)\le g_j(v)$.
      If $r=\alpha$, then by the definition of $D$,
      \[
            D t_j(\alpha)\le (1+\alpha/v)t_j(\alpha)\le g_j(v).
      \]
      Otherwise $r=\lfloor Dv\rfloor\ge k$, so $Dv/r<1+1/r\le c$.
      By work monotonicity,
      \[
            D t_j(r)\le\frac{Dv}{r}\frac{\alpha\,t_j(\alpha)}v
            \le c\,\frac{\alpha\,t_j(\alpha)}v\le g_j(v).\qedhere
      \]
\end{proof}

At most one of the $D$ proposals covers any given point in time.
Hence, choosing one uniformly at random gives an expected demand of
at most $r/D\le v$ machines. Fixing a particular start increases the
expected demand at that time by $r-r/D<k$.

We now choose the budgets $v_j$ by a minimum-cost flow.
Add a source $s$ with an arc to each job without predecessors and a
sink $t$ with an arc from each job without successors. Set
\begin{equation}\label{eq:flowparams}
      P=(1-3/k)m,\qquad \Delta=\frac{m}{2kn},\qquad
      B=\frac P\Delta=2(k-3)n .
\end{equation}
We send $B$ integral units of flow from $s$ to $t$. Each unit follows
a path and contributes $\Delta$ to the budget of every job on this path.
In addition, we give each job one unit of budget $\Delta$, so that
even jobs on paths carrying no flow receive a positive budget.
If $q_j$ units pass through job $j$, we obtain
\[
      v_j=(q_j+1)\Delta,\qquad \ell_j=g_j(v_j).
\]
In particular, the flow specifies only how long the windows are.
We will assign the actual machines later.

We choose an integral flow maximising
\begin{equation}\label{eq:flow}
      \sum_{j\in J}\sum_{h=1}^{q_j}g_j(h\Delta).
\end{equation}
Thus, the reward for sending one more unit through job $j$ is
$g_j((q_j+1)\Delta)$, the current length of its window.
This is a minimum-cost flow problem. Split each job into two vertices
and connect them by $B$ parallel arcs of capacity one with costs
$-g_j(\Delta),-g_j(2\Delta),\ldots,-g_j(B\Delta)$. All incoming arcs
end at the first vertex and all outgoing arcs start at the second.
Give the remaining arcs capacity $B$ and cost zero. Since $g_j$ is
nonincreasing, the first $q_j$ arcs are the cheapest ones for sending
$q_j$ units through $j$. Hence an integral minimum-cost flow of value
$B$ maximises \eqref{eq:flow}. We can find such a flow in polynomial
time~\cite{Orl93}.

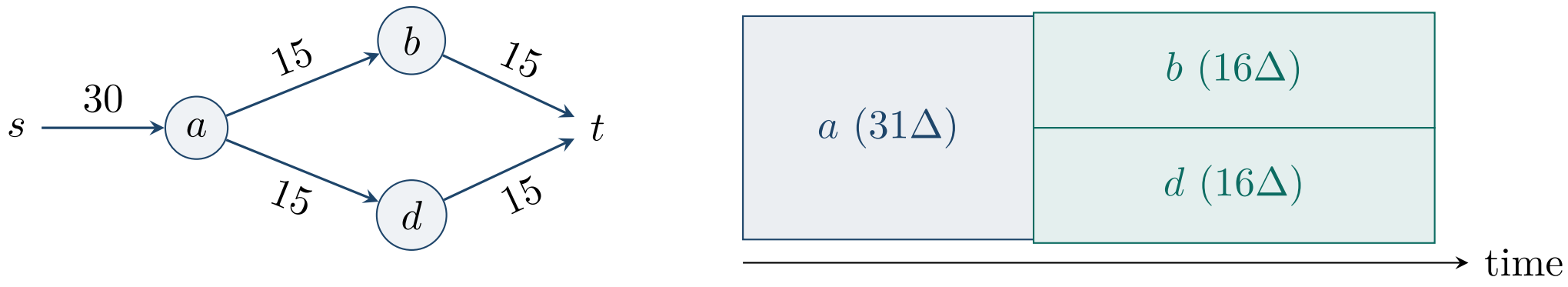
\begin{figure}[htbp]
      \centering
      \begin{tikzpicture}[x=1cm,y=1cm,font=\small,
                  job/.style={circle,draw=deepblue,fill=deepblue!7,inner sep=3pt},
                  route/.style={->,>=stealth,semithick,draw=deepblue}]
            \node (s) at (0,0) {$s$};
            \node[job] (a) at (1.55,0) {$a$};
            \node[job] (b) at (3.4,.75) {$b$};
            \node[job] (d) at (3.4,-.75) {$d$};
            \node (t) at (5.0,0) {$t$};
            \draw[route] (s)--node[above]{$30$}(a);
            \draw[route] (a)--node[above,sloped]{$15$}(b);
            \draw[route] (a)--node[below,sloped]{$15$}(d);
            \draw[route] (b)--node[above,sloped]{$15$}(t);
            \draw[route] (d)--node[below,sloped]{$15$}(t);
            \begin{scope}[shift={(6.25,0)}]
                  \draw[deepblue,fill=deepblue!9] (0,-.96) rectangle (2.5,.96)
                        node[midway] {$a\ (31\Delta)$};
                  \draw[deepteal,fill=deepteal!11] (2.5,0) rectangle (5.95,.99)
                        node[midway] {$b\ (16\Delta)$};
                  \draw[deepteal,fill=deepteal!11] (2.5,-.99) rectangle (5.95,0)
                        node[midway] {$d\ (16\Delta)$};
                  \draw[->,>=stealth] (0,-1.16)--(6.24,-1.16) node[right]{time};
            \end{scope}
      \end{tikzpicture}
      \caption{Job $a$ precedes two identical jobs $b$ and $d$. For
            $k=8$ and $n=3$, all $30$ units visit $a$ and split evenly
            between $b$ and $d$. The height of a window represents its
            budget. The maximum sum of simultaneous budgets is $32\Delta$.}
      \label{fig:flow}
\end{figure}

Starting at time zero, we open the window $J_j$ of length $\ell_j$
as soon as the windows of all predecessors of $j$ have ended.
All windows are half-open. We denote the end of the last window by
$H_0$. An example is given in \cref{fig:flow}.

\begin{lemma}\label{lem:windows}
      The windows satisfy
      \[
            \sum_{j:\,\theta\in J_j}v_j\le P+\frac{m}{2k}
            \quad\text{for every time }\theta,\qquad
            H_0\le \left(1+\frac{c}{1-3/k}\right)\OPT .
      \]
\end{lemma}
\begin{proof}
      Given an integral flow maximising \eqref{eq:flow}, we decompose
      it into $B$ paths $R_1,\ldots,R_B$ from $s$ to $t$, one for each
      unit of flow. The same path may occur several times.

      Fix a time $\theta$. The jobs on each path form a chain, so their
      windows are pairwise disjoint. Thus, each path contains at most
      one job $j$ with $\theta\in J_j$. Since $q_j$ counts the paths
      containing $j$, we obtain
      \[
            \sum_{j:\,\theta\in J_j}v_j
            =\Delta\sum_{j:\,\theta\in J_j}(q_j+1)
            \le (B+n)\Delta=P+\frac{m}{2k},
      \]
      where the last equality follows from the definitions of $B$ and $\Delta$.
      This shows the first statement of the lemma.

      To bound $H_0$, let $C$ be a path from $s$ to $t$ of maximum
      total window length. Since we open each window as soon as the
      windows of all predecessors have ended, $H_0=\sum_{j\in C}\ell_j$.

      Let $R$ be any of the paths $R_1,\ldots,R_B$. In the precedence
      graph we replace $R$ by $C$. The resulting $B$ paths define a
      feasible flow, as we can again use the cheapest available arcs
      at each job. Each job in
      $C\setminus R$ gains one unit of flow and each job in
      $R\setminus C$ loses one unit. By optimality, the gain in
      \eqref{eq:flow} on $C\setminus R$ is at most the loss on
      $R\setminus C$. Hence
      \[
            \sum_{j\in C\setminus R}g_j((q_j+1)\Delta)
            \le \sum_{j\in R\setminus C}g_j(q_j\Delta).
      \]
      For each $j\in C\cap R$, we have
      $g_j((q_j+1)\Delta)\le g_j(q_j\Delta)$ since $g_j$ is
      nonincreasing.
      Since $C$ is by choice the path with maximum total window length, adding these inequalities gives
      \begin{equation}\label{eq:windowpath}
            H_0=\sum_{j\in C}g_j((q_j+1)\Delta)
            \le\sum_{j\in R}g_j(q_j\Delta).
      \end{equation}

      Let $\alpha_j^\star$ be the number of machines assigned to job $j$ in
      an optimal schedule and put $d_j=t_j(\alpha_j^\star)$. The jobs on each
      path run in sequence, and the total work is at most $m\OPT$.
      Thus,
      \begin{equation}\label{eq:pathwork}
            \sum_{j\in J}q_jd_j
            =\sum_{i=1}^B\sum_{j\in R_i}d_j\le B\OPT,
            \qquad \sum_{j\in J}\alpha_j^\star d_j\le m\OPT.
      \end{equation}
      Combining these bounds, we obtain
      \begin{align*}
            H_0 & \le \frac1B\sum_{i=1}^B\sum_{j\in R_i}g_j(q_j\Delta)
                &                                                      & \text{by averaging \eqref{eq:windowpath} over the $B$ paths}     \\
                & = \frac1B\sum_{j:\,q_j>0}q_jg_j(q_j\Delta)
                &                                                      & \text{since }q_j=|\{i:j\in R_i\}|                                \\
                & \le \frac1B\sum_{j\in J}q_jd_j
            +\frac{c}{B\Delta}\sum_{j\in J}\alpha_j^\star d_j
                &                                                      & \text{by \eqref{eq:windowlength} with $\alpha=\alpha_j^\star$}   \\
                & \le \OPT+\frac{cm\OPT}{P}
                &                                                      & \text{by \eqref{eq:pathwork} and $B\Delta=P$}                    \\
                & = \left(1+\frac{c}{1-3/k}\right)\OPT.
                &                                                      & \text{by the definition of $P$ in \eqref{eq:flowparams}}\qedhere
      \end{align*}
\end{proof}

For each job $j$, we use its budget $v_j$ to construct the $D_j$
proposals on $r_j$ machines as described above. We choose one proposal
per job uniformly at random, independently of the other jobs.
At any time $\theta$, the expected demand of job $j$ is at most
$r_j/D_j\le v_j$ if $\theta\in J_j$ and zero otherwise. By
\cref{lem:windows}, the total expected demand is therefore at most
$P+m/(2k)=(1-5/(2k))m$. This leaves a margin of $5m/(2k)$ machines,
whereas choosing a proposal can increase the demand of any one job
above its mean by less than $k$.

Consider the randomly chosen proposals in order of their start times, breaking
ties by job index. We keep one machine in reserve. If at least $r_j$
of the other $m-1$ machines are free at the proposed start $S_j$ of
job $j$, we accept its proposal and assign it to any $r_j$ of these
machines for its entire execution. Otherwise, we reject the proposal
and set job $j$ aside to run on the reserved machine for $t_j(1)$
time units.

Let $Z_j$ be the total number of machines requested by all chosen
proposals covering $S_j$. We count $j$ itself,
all jobs starting at the same time and even proposals we have already
rejected. If we reject $j$, the accepted jobs still running at $S_j$
and $j$ together require at least $m$ machines. Hence $Z_j\ge m$.

We want to choose the starts so that the rejected jobs take little
time on the reserved machine. Following Raghavan~\cite{Rag88}, we
bound this time by a sum whose average is easy to compute. Set
$a=1+1/k^2$. Since $a^{Z_j-m}\ge1$ whenever we reject $j$, we have
\[
      \sum_{j\text{ rejected}}t_j(1)
      \le \Phi\coloneqq\sum_{j\in J}t_j(1)\,a^{Z_j-m}.
\]
Consider the $j$-th summand $t_j(1)a^{Z_j-m}$ of $\Phi$ and fix the
proposed start $S_j=s$. Job $j$ itself requests $r_j$ machines at $s$.
If the chosen proposal of another job $i$ covers $s$, it adds $r_i$
to the exponent $Z_j-m$ and thus multiplies the $j$-th summand by
$a^{r_i}$. Otherwise, it adds zero to the exponent and the
corresponding factor is $a^0=1$.

Let $\rho_i(s)$ be the probability that the chosen proposal of $i$
covers $s$. It is $1/D_i$ if one of its proposals covers $s$ and zero
otherwise. The expected value of the factor contributed by $i$ is
\[
      \rho_i(s)a^{r_i}+(1-\rho_i(s))\cdot 1
      =1+\rho_i(s)(a^{r_i}-1).
\]
Since we choose the proposals independently, we can multiply these
expected values to obtain
\begin{equation}\label{eq:product}
      \E\bigl[a^{Z_j-m}\mid S_j=s\bigr]
      =a^{r_j-m}\prod_{i\ne j}
      \bigl(1+\rho_i(s)(a^{r_i}-1)\bigr).
\end{equation}

\begin{lemma}\label{lem:overload}
      For every job $j$ and each of its proposed starts $s$ we have
      \[
            \Pr(Z_j\ge m\mid S_j=s)
            \le \E\bigl[a^{Z_j-m}\mid S_j=s\bigr]\le\frac1{km}.
      \]
\end{lemma}
\begin{proof}
      Since $a=1+1/k^2>1$, we have $Z_j\ge m$ if and only if
      $a^{Z_j-m}\ge1$. Conditioning on $S_j=s$ and applying Markov's
      inequality to the nonnegative random variable $a^{Z_j-m}$ with
      threshold one gives
      \[
            \Pr(Z_j\ge m\mid S_j=s)
            =\Pr(a^{Z_j-m}\ge1\mid S_j=s)
            \le \E\bigl[a^{Z_j-m}\mid S_j=s\bigr].
      \]
      To prove the second inequality, we bound each factor in
      \eqref{eq:product} in terms of the budget of the corresponding
      job. Only jobs whose windows contain $s$ can contribute a factor
      different from one.

      Consider such a job $i\ne j$. If $D_i=1$, then $r_i\le v_i$ by
      \cref{lem:choices}. Its factor is at most $a^{r_i}$, and using
      $1+x\le e^x$ we obtain
      \[
            a^{r_i}
            =\left(1+\frac1{k^2}\right)^{r_i}
            \le e^{r_i/k^2}
            \le e^{v_i/k^2}
            =\exp(v_i/k^2)
            \le \exp\left(\frac{v_i}{k(k-1)}\right).
      \]
      If $D_i\ge2$, then $r_i/2\le r_i-r_i/D_i<k$ by
      \cref{lem:choices}. We use $r_i<2k$ to bound the binomial
      expansion of $a^{r_i}-1$ by a geometric series. Write
      \[
            a^{r_i}-1=\left(1+\frac1{k^2}\right)^{r_i}-1
            =\sum_{\ell=1}^{r_i}T_\ell,\text{  with}\qquad
            T_\ell=\binom{r_i}{\ell}\frac1{k^{2\ell}}.
      \]
      The first term is $T_1=r_i/k^2$. For $1\le\ell<r_i$, the ratio
      of successive terms satisfies
      \[
            \frac{T_{\ell+1}}{T_\ell}
            =\frac{\binom{r_i}{\ell+1}}{\binom{r_i}{\ell}}\cdot\frac1{k^2}
            =\frac{r_i-\ell}{\ell+1}\cdot\frac1{k^2}
            \le\frac{r_i-1}{2k^2}<\frac1k.
      \]
      Thus $T_\ell\le T_1(1/k)^{\ell-1}$, and hence
      \[
            a^{r_i}-1
            \le\frac{r_i}{k^2}\sum_{\ell=0}^{\infty}\left(\frac1k\right)^\ell
            =\frac{r_i}{k^2}\cdot\frac1{1-1/k}
            =\frac{r_i}{k(k-1)}.
      \]
      Substituting this bound into the factor for job $i$ in
      \eqref{eq:product} gives
      \begin{align*}
            1+\rho_i(s)(a^{r_i}-1)
             & \le 1+\frac{\rho_i(s)r_i}{k(k-1)}                                                     \\
             & \le 1+\frac{v_i}{k(k-1)}
             &                                         & \text{since }\rho_i(s)r_i\le r_i/D_i\le v_i \\
             & \le \exp\left(\frac{v_i}{k(k-1)}\right)
             &                                         & \text{by }1+x\le e^x.
      \end{align*}

      For job $j$ we have fixed its start, so we must count all $r_j$
      machines. By \cref{lem:choices}, $r_j<r_j/D_j+k\le v_j+k$.
      Hence $a^{r_j}\le\exp((v_j+k)/(k(k-1)))$. This extra $k$ fits
      within our margin, since by \cref{lem:windows} and $m\ge2k^2$,
      \[
            k+\sum_{i:\,s\in J_i}v_i
            \le k+P+\frac{m}{2k}\le (1-2/k)m .
      \]
      Multiplying the bounds in \eqref{eq:product} and using
      $\log a\ge 1/k^2-1/(2k^4)$ gives
      \begin{align*}
            \E\bigl[a^{Z_j-m}\mid S_j=s\bigr]
             & \le \exp\left(\frac{(1-2/k)m}{k(k-1)}-m\log a\right) \\
             & \le \exp\left(\frac{m}{k^2}
            \left(-\frac1{k-1}+\frac1{2k^2}\right)\right)
            \le e^{-m/k^3}.
      \end{align*}
      Finally, $m/k^3-\log(km)$ is increasing for $m\ge M(k)$. At
      $m=M(k)$, putting $b=\lceil\log_2(2k)\rceil$, we have
      $km=4k^4b\le(2k)^5\le 2^{5b}$. Thus $\log(km)\le5b\log 2<4b=m/k^3$,
      which gives $e^{-m/k^3}\le1/(km)$.
\end{proof}

Averaging over the possible starts of each job and summing over all
jobs, we obtain from \cref{lem:overload} and \eqref{eq:work} that
\begin{equation}\label{eq:loss}
      \E\Phi\le\frac1{km}\sum_{j\in J}t_j(1)
      =\frac{\wt(J)}{km}\le\frac{\OPT}{k}.
\end{equation}
We now choose the proposed starts deterministically, one job at a
time. For each possible start of the next job, we compute the
conditional expectation of $\Phi$ given this start and all previously
fixed starts. We choose a start that minimises this expectation.

To evaluate a candidate start, we temporarily fix it. For each job
$i$ whose start is now fixed, $\rho_i(s)$ is one if its proposal
covers $s$ and zero otherwise. For each job $j$, we average the
right-hand side of \eqref{eq:product} over its remaining possible
starts and multiply by $t_j(1)$. Summing over all jobs gives the
conditional expectation of $\Phi$.

Since the possible starts of the next job are equally likely, the
current conditional expectation is the average of the values we
compare. Choosing a minimum therefore never increases the conditional
expectation. Once all starts are fixed, it equals $\Phi$, so
\eqref{eq:loss} gives $\Phi\le\OPT/k$.

\begin{proof}[Proof of \cref{thm:many}]
      It remains to insert the rejected jobs. We cannot simply append
      them to the schedule, as a rejected job may have an accepted
      successor. As in \cref{lem:insert}, we pause the start of new jobs
      while the jobs already running continue their execution. Here
      we execute all rejected jobs on the one reserved machine.

      For each proposed start time $s$, let $b_s$ be the sum of the
      one-machine processing times of the jobs rejected at $s$ and
      let $G(s)=\sum_{t<s}b_t$. Starting at time $s+G(s)$, execute these
      rejected jobs consecutively in any order. The accepted jobs with
      proposed start $s$ start at $s+G(s)+b_s$ and keep their assigned
      machines.

      Consider a job with proposed interval $[s,f)$. Its actual start
      is at least $s+G(s)$ and it finishes by $f+G(f)$, since $s<f$
      implies $G(s)+b_s\le G(f)$. Thus, any two disjoint proposed
      intervals keep their order. This proves that the accepted jobs
      on each machine do not overlap and that all precedence constraints
      are satisfied. By \cref{lem:windows} and \eqref{eq:loss},
      \[
            \Cmax\le H_0+\sum_s b_s\le H_0+\Phi
            \le\left(1+\frac{1+1/k}{1-3/k}+\frac1k\right)\OPT.
      \]

      The flow network has $O(n)$ vertices and $O(nB+|E|+n)$ arcs,
      where $B=2(k-3)n$. We can compute each arc cost by considering
      the $m$ entries of a processing time table. These costs and all
      window endpoints have polynomial encoding length. By
      \cref{lem:choices}, each job has at most
      $\lceil k/\Delta\rceil=\lceil 2k^2n/m\rceil$ proposals.
      Each product in the derandomisation has at most $n$ factors,
      with powers of the rational number $a$ of exponent at most
      $m$ in absolute value. Since the input lists all $m$ processing
      times of each job, the bit lengths and the number of arithmetic
      operations are polynomial in the input length and $k$.
\end{proof}

We now combine \cref{thm:fixed,thm:many} to prove \cref{thm:main}.
Recall that $k=\lceil8/\varepsilon\rceil\ge8$. If $m<M(k)$, we apply
\cref{thm:fixed} with $\delta=8/k$ and obtain an approximation ratio
of at most $2-1/m+8/k\le2+\varepsilon$. If $m\ge M(k)$, then
\cref{thm:many} gives an approximation ratio of at most
\[
      1+\frac{1+1/k}{1-3/k}+\frac1k
      =2+\frac4{k-3}+\frac1k
      \le 2+\frac8k\le2+\varepsilon .
\]
For fixed $\varepsilon$, both $k$ and $M(k)$ are constants. In the
first case, $m/\delta<kM(k)/8$, so the exponent in the running time
is also bounded by a constant. Thus, in both cases the algorithm is
deterministic and runs in polynomial time.

\section*{Declaration of Generative AI Use}
The authors worked together with OpenAI Codex and Astra to develop and check arguments, including the minimum-cost flow construction, and to draft and revise the text.
The authors reviewed and edited the content and take full responsibility for the publication.

\printbibliography

\clearpage
\appendix
\section{Hardness of Approximation Below Two}\label{sec:lower}

We prove \cref{thm:hard} by constructing instances in which all jobs
have processing time $t(\alpha)=(1+1/\alpha)/2$. Recall the two lower bounds
on the makespan from \cref{sec:algorithm}. A large number
of independent jobs may require almost all machines for a long time,
whereas a long chain of jobs may take just as much time using only a
small fraction of the machines. If we can execute both sets of jobs
simultaneously, the makespan is close to the larger of the two bounds.
If the precedence constraints force us to execute them consecutively,
the makespan is close to their sum.

Following Bazzi and Norouzi-Fard~\cite[Section~4.2]{BN15}, we alternate
layers of independent jobs with layers of chains. We would like to
distinguish between two cases. In the first case, we can partition
each layer into blocks and start the first blocks of the next layer
while the last blocks of the current layer are still running. In the
second case, almost all jobs of a layer have to wait for almost all
jobs of the preceding layer to finish. The following lemma gives
the precedence constraints we need. In the first case, we allow an
arc to go back by one block. This relaxation of the ordering condition
in~\cite[Hypothesis~5]{BN15} costs us only one extra time unit per
layer. We first give the scheduling reduction and then prove the lemma.

\Needspace{12\baselineskip}
\begin{lemma}[Layered graph gap]\label{lem:layers}
      Fix an integer $q\ge4$. There is a polynomial-time reduction from
      \textnormal{\textsc{3-Sat}} to a directed graph with $2q$ layers
      $V_0,\ldots,V_{2q-1}$ of $N$ vertices each, where $q$ divides $N$.
      Arcs go only from $V_i$ to $V_{i+1}$. The following properties hold.
      \begin{description}[font=\normalfont\scshape,leftmargin=12mm]
            \item[Yes] If the formula is satisfiable, each layer admits
                  a partition into $q$ blocks of size $N/q$, numbered from
                  $0$ to $q-1$. The block numbers $c(x)$ satisfy
                  $c(x)\le c(y)+1$ on every arc $x\to y$.
            \item[No] If the formula is unsatisfiable, every two sets of
                  $N/q$ vertices in consecutive layers have an arc from the
                  first set to the second.
      \end{description}
\end{lemma}

\begin{proof}[Proof of \cref{thm:hard} assuming \cref{lem:layers}]
      Choose an integer $q>13/\varepsilon$ and construct the graph of
      \cref{lem:layers}. We replace each vertex in an even layer by
      $q^4$ independent jobs and each vertex in an odd layer by a chain
      of $2q$ jobs. For each arc $x\to y$, all jobs corresponding to $x$
      have to finish before any job corresponding to $y$ can start.
      We call the jobs corresponding to one vertex a \emph{group}.
      Every job has processing time $t(\alpha)=(1+1/\alpha)/2$ on $\alpha$ machines.

      To motivate the number of machines, consider one block of
      $N/q$ groups in an even layer. We can execute the entire block
      in one time unit by assigning one machine to each of its
      $(N/q)q^4=q^3N$ jobs. Thus, the $q$ blocks together take $q$ time
      units. On the other hand, assigning $q$ machines to each job
      of a chain gives a processing time of $2q\,t(q)=q+1$ for the
      chain. Even if all $qN$ chains of the entire instance run in
      parallel, they require only $q^2N$ machines. We therefore set
      $m=q^3N+q^2N$. \Cref{tab:groups} summarises these assignments.

      \begin{table}[htbp]
            \centering\normalfont
            \caption{The two types of groups and their execution in the \yes\ case.}
            \label{tab:groups}
            \begin{tabular}{@{}llcc@{}}
                  \toprule
                  Layer & Group at one vertex    & Machines per job & Group duration $d_i$ \\
                  \midrule
                  Even  & $q^4$ independent jobs & $1$              & $1$                  \\
                  Odd   & A chain of $2q$ jobs   & $q$              & $q+1$                \\
                  \bottomrule
            \end{tabular}
      \end{table}

      Suppose first that the formula is satisfiable. We start the blocks of each
      layer one time unit apart in the order given by
      \cref{lem:layers}. Since an arc can go back by one block, we
      leave one additional time unit between the completion of the
      first block of a layer and the start of the first block of the
      next layer. More precisely, let $o_0=0$ and
      $o_{i+1}=o_i+d_i+1$, where $d_i$ is the duration of a group in
      layer $i$. We start the group of $x\in V_i$ at time $o_i+c(x)$,
      executing its jobs simultaneously in even layers and consecutively
      in odd layers. For each arc $x\to y$ we have
      \[
            o_i+c(x)+d_i\le o_i+d_i+1+c(y)=o_{i+1}+c(y).
      \]
      Hence, all precedence constraints are satisfied. Consecutive
      even layers start $q+4$ time units apart and each finishes after
      $q$ time units. Thus, at most one even block is running at any
      time, leaving the $q^2N$ machines needed for the chains.
      As the last block of a layer starts $q-1$ time units after its
      first block, the makespan is at most
      \begin{equation}\label{eq:yes-time}
            (q-1)+\sum_{i=0}^{2q-1}d_i+(2q-1)=q^2+5q-2 .
      \end{equation}

      Suppose now that the formula is unsatisfiable and consider an
      arbitrary feasible schedule. We show that almost all groups of
      each layer have to finish before a substantial part of the next
      layer can start. A group starts when its first job starts and
      finishes when its last job finishes. Let $T_{-1}=0$ and let $T_i$
      be the earliest time by which at least $N-N/q$ groups of layer
      $i$ have finished.

      We claim that for $i>0$ fewer than $N/q$ groups of layer $i$ can
      start strictly before $T_{i-1}$. Indeed, by the minimality of
      $T_{i-1}$, more than $N/q$ groups of the previous layer finish at
      or after $T_{i-1}$, and none of them can have an arc to such an
      early starter. If there were at least $N/q$ early starters,
      this would contradict the \no\ case of \cref{lem:layers}.

      At least $N-N/q$ groups have finished by $T_i$ and at most
      $N/q$ of them started before $T_{i-1}$. Thus, at least
      $(1-2/q)N$ groups of layer $i$ execute entirely in
      $[T_{i-1},T_i]$. In particular, these intervals are ordered.
      Since $\alpha\,t(\alpha)=(\alpha+1)/2\ge1$, we obtain for each even layer
      \[
            T_i-T_{i-1}\ge\frac{(1-2/q)Nq^4}{q^3N+q^2N}
            =q\left(1-\frac3{q+1}\right).
      \]
      In an odd layer a single complete chain takes at least $q$ time
      units, since each job lasts at least $1/2$. The schedule has length
      at least $T_{2q-1}$. Summing over the $q$ even and $q$ odd layers gives
      \begin{equation}\label{eq:no-time}
            \OPT\ge q^2\left(2-\frac3{q+1}\right)>q(2q-3).
      \end{equation}

      Since \eqref{eq:yes-time} is below $q(q+5)$, the ratio of the
      lower to the upper bound exceeds
      $(2q-3)/(q+5)=2-13/(q+5)>2-\varepsilon$. Hence a
      $(2-\varepsilon)$-approximation would return a makespan below
      $q(2q-3)$ precisely for satisfiable formulas. A path visits at
      most one group per layer and contains at most $q(2q+1)$ jobs.
      All jobs, arcs and explicit rational tables have polynomial
      total size for fixed $q$.
\end{proof}

Replacing the moldable jobs by ordinary unit jobs gives the same
threshold for classical precedence scheduling.

\begin{corollary}\label{cor:unit}
      For every fixed $0<\varepsilon<1$ it is NP-hard to approximate
      $P\mid\mathrm{prec},p_j=1\mid\Cmax$ within $2-\varepsilon$.
      The statement also holds if preemption is allowed.
\end{corollary}
\begin{proof}
      Keep $q$ and $m$ from the proof of \cref{thm:hard}. Give every
      job unit duration on one machine and shorten each odd-layer
      chain to $q$ jobs, so odd groups have duration $d_i=q$. With the
      offsets $o_i$ recomputed from these durations, the start times of
      the \yes\ case remain feasible, each chain now needs one
      machine, and the horizon is at most $q^2+4q-2<q(q+5)$. The ratio
      computation in the proof of \cref{thm:hard} therefore applies
      unchanged.

      In the \no\ case, the argument using $T_i$ depends only on the
      first start and the last completion of each group. It therefore
      applies even if jobs may be preempted. Each even group still
      requires $q^4$ units of work and each odd group contains a chain
      of length $q$. Hence, \eqref{eq:no-time} remains valid.
\end{proof}

To construct the layered graph of \cref{lem:layers}, we use the following hardness
result for Uniform Sparsest Cut. We state the bound on the total edge
weight explicitly, since we will need it to show that the number of
vertices in a layer is polynomial in the input size.

\begin{lemma}[{\cite[Lemma~3]{Bon26}}]\label{lem:cut}
      For every fixed integer $h\ge1$ a polynomial-time reduction maps
      a \textnormal{\textsc{3-Sat}} instance to an undirected graph on $n\ge2$ vertices
      with nonnegative rational edge weights of sum at most $W_0(h)$,
      a constant depending only on $h$. For $A\subseteq[n]$ write
      $p_A=|A|/n$ and let $\partial A$ be its crossing edges.
      Put $\eta=1/40000$.
      \begin{description}[font=\normalfont\scshape,leftmargin=12mm]
            \item[Yes] For a satisfiable formula some $A$ has
                  $p_A\in[\eta,1-\eta]$ and $w(\partial A)\le1$.
            \item[No] For an unsatisfiable formula every $A$ satisfies
                  $w(\partial A)\ge h p_A(1-p_A)$.
      \end{description}
\end{lemma}

To see how the formulation above follows from Bonnet's lemma, note that
a cut $A$ separates $|A|(n-|A|)$ pairs of vertices. For unit demands,
a lower bound of $h/n^2$ on the sparsity therefore gives
$w(\partial A)\ge h p_A(1-p_A)$. Bonnet derives this result from
the reduction in~\cite[Sections~7--8]{OAI26c}.

We use a sparse balanced cut $A$ to order the vertices of each layer.
Membership in $A$ distinguishes only two classes, whereas we need
$q$ blocks. We therefore represent each vertex of a layer by a word of
length $d$ and count how many of its letters meet $A$. This gives us
a score between zero and $d$ by which we can order the words.

Each letter represents a set of one or two vertices of the cut graph,
called its \emph{support}. Most letters represent the same single
vertex in every layer. For the remaining letters we start with one
endpoint of an edge and may add the other endpoint in a later layer.
Adding this endpoint can change whether the support meets $A$ only if
the edge crosses the cut. By choosing the frequency of each edge
according to its weight, we can relate the change in the scores to
the weight of the cut.

Fix $q\ge4$ and let $b=2q$ be the number of layers. For the remainder
of the construction, $n$ denotes the number of vertices of the cut graph.
All parameters introduced below are local to this construction.
We choose the parameters, including the integer $h$ in \cref{lem:cut},
at the end of the proof. To represent the weights by a polynomial number
of copies of each edge, we merge parallel edges, discard loops and round
the edge weights upwards. Let
\[
      u_e=\frac{\lceil n^2w_e\rceil}{n^2},\qquad
      W=h+\sum_e u_e,\qquad h\le W\le h+W_0(h)+1.
\]
The lower bound in the \no\ case is preserved since $u_e\ge w_e$.
There are at most $n^2/2$ edges and the weight of each edge increases
by less than $1/n^2$. Thus, in the \yes\ case we still have a balanced
cut $A$ with $u(\partial A)\le2$.

For an integer $R\ge2$ let $r=1/R$. We use the alphabet
\[
      \Omega=[n]\times[R]\times[n^2W]\times[b]\times\{0,1\}
\]
with the uniform distribution $\mu$. We assign $n^2u_e$ positions
of the third factor to each edge $e$ and leave $hn^2$ positions blank.
Number the endpoints of each edge $0$ and $1$ in arbitrary order.
For a letter $\omega=(v,j,s,t,z)$ we define its support
$S_i(\omega)$ in layer $i\in\{0,\ldots,b-1\}$ as follows.
\begin{itemize}[leftmargin=*,itemsep=2pt]
      \item If $j\ne1$ or $s$ is blank, use $\{v\}$.
      \item Otherwise $s$ belongs to an edge $e$. Use the singleton
            consisting of endpoint $z$ of $e$ if $t>i$, and both endpoints
            of $e$ if $t\le i$.
\end{itemize}
For a set $A\subseteq[n]$, let $a_i(A)$ be the probability that
$S_i(\omega)$ intersects $A$ for a uniformly chosen letter $\omega$.
Write $\lambda=r/W$ and $\beta=\lambda h/(2b)$. The support can
differ from $\{v\}$ only if $j=1$, which occurs with probability $r$.
The probability that $j=1$ and $s$ belongs to a particular edge $e$
is $ru_e/W=\lambda u_e$. Such an edge gives a new intersection with
$A$ in the transition from $i$ to $i+1$ precisely if it crosses the
cut, $t=i+1$ and $z$ selects the outside endpoint. The last two events
have joint probability $1/(2b)$. Hence
\begin{equation}\label{eq:shift}
      |a_i(A)-p_A|\le r,\qquad
      a_{i+1}(A)-a_i(A)=\frac{\lambda}{2b}u(\partial A).
\end{equation}

In particular, for a sparse cut the probability of meeting $A$
changes only slightly from one layer to the next. In the \no\ case,
it increases by at least $\beta p_A(1-p_A)$ for every set $A$. We
will use these two consequences of \eqref{eq:shift} separately.

We now choose integers $L\ge1$ and $k\ge0$ and set $d=L^2$. Each
layer consists of all words in $\Omega^d$. Since $b=2q$ divides $|\Omega|$, the layer size
$N=|\Omega|^d$ is divisible by $q$. Draw an
arc from $x$ in layer $i$ to $y$ in layer $i+1$ precisely when
\begin{equation}\label{eq:arc}
      \#\{j\in[d]:S_i(x_j)\not\subseteq S_{i+1}(y_j)\}\le k .
\end{equation}
We allow up to $k$ exceptions since even two large sets of words
can impose incompatible conditions on the first coordinate, making
inclusion in every coordinate impossible. Each
exception can decrease the number of coordinates meeting $A$ by at
most one. We will choose $k$ small compared with $L=\sqrt d$ to
control this decrease.

Suppose first that the formula is satisfiable and fix a set $A$ with
$p_A\in[\eta,1-\eta]$ and $u(\partial A)\le2$. To determine the
block of a word $x$ in layer $i$, we give it the score
\[
      Z_i(x)=\#\{j\in[d]:S_i(x_j)\cap A\ne\varnothing\}.
\]
We order each layer by increasing score, breaking ties arbitrarily,
and divide this order into $q$ consecutive blocks of equal size.
For an arc $x\to y$ we know that $Z_{i+1}(y)\ge Z_i(x)-k$. To turn
this inequality into a bound on the block numbers, we have to account
for two effects. Many words could have almost the same score as $x$,
and the distribution of scores could change from layer $i$ to layer
$i+1$. The two terms in the following lemma bound these effects.

\begin{lemma}\label{lem:rank}
      Put $C=2/\sqrt\eta=400$. The block numbers satisfy the
      \yes\ condition of \cref{lem:layers} if
      \begin{equation}\label{eq:yes-bound}
            (2k+1)C/L+\frac{2d\beta}{h(k+1)}\le 1/q .
      \end{equation}
\end{lemma}
\begin{proof}
      To compare the score distributions, we evaluate the two scores
      on the \emph{same} uniformly chosen word $U$,
      writing $X=Z_i(U)$ and $Y=Z_{i+1}(U)$. Then
      $X\sim\operatorname{Bin}(d,a_i(A))$ by independence of the $d$
      letters. Moreover, $X\le Y$ since
      $S_i(\omega)\subseteq S_{i+1}(\omega)$ for every letter.
      By \eqref{eq:shift} and $u(\partial A)\le2$,
      \[
            \E(Y-X)\le d\lambda/b=2d\beta/h .
      \]
      Write $a=a_i(A)$. The uniform singleton part has mass at least
      $1-r\ge1/2$, so $a\ge(1-r)p_A$ and $1-a\ge(1-r)(1-p_A)$ are at
      least $\eta/2$. Hence $a(1-a)\ge\eta/4$.
      Consequently, the probability of any single score is at most
      $1/\sqrt{da(1-a)}\le C/L$.
      For completeness, Fourier inversion bounds any atom by
      \[
            \frac1{2\pi}\int_{-\pi}^{\pi}|1-a+ae^{it}|^d\,dt
            \le \frac1{2\pi}\int_{\mathbb R}
            \exp\left(-\frac{2da(1-a)t^2}{\pi^2}\right)\,dt
            \le\frac1{\sqrt{da(1-a)}} ,
      \]
      using $|1-a+ae^{it}|^2=1-4a(1-a)\sin^2(t/2)$ and
      $\sin(|t|/2)\ge |t|/\pi$ on $[-\pi,\pi]$.

      Number ranks from $0$ to $N-1$. On an arc $x\to y$, let
      $s=Z_i(x)$. By \eqref{eq:arc}, $Z_{i+1}(y)\ge s-k$, since each
      inclusion $S_i(x_j)\subseteq S_{i+1}(y_j)$ preserves a meeting with $A$.
      Bounding the rank of $x$ by counting scores at most $s$, and
      that of $y$ from below by counting scores strictly below $s-k$,
      gives
      \begin{align*}
            \frac{\operatorname{rank}(x)-\operatorname{rank}(y)}{N}
             & \le \Pr(X\le s)-\Pr(Y\le s-k-1)        \\
             & \le \Pr(s-2k\le X\le s)+\Pr(Y-X>k)     \\
             & \le (2k+1)C/L+\frac{2d\beta}{h(k+1)} .
      \end{align*}
      The second inequality follows by considering $X<s-2k$ and
      $Y-X\le k$ together. The last uses Markov's inequality and
      integrality. By \eqref{eq:yes-bound} the ranks can decrease by at
      most $N/q$, so the block number
      $c(x)=\lfloor q\operatorname{rank}(x)/N\rfloor$ decreases by at most
      one.
\end{proof}

Suppose now that the formula is unsatisfiable. Consider two sets of
words, one in layer $i$ and one in layer $i+1$, each containing at
least a $1/q$ fraction of its layer. To find an arc between these
sets, we choose a uniformly distributed word from each set. We are
free to correlate the two choices. Our goal is to do so in such a
way that the expected number of coordinates violating the inclusion
in \eqref{eq:arc} is less than $k+1$. Then some pair of words has
at most $k$ such coordinates.

We choose the words one coordinate at a time. If both next letters
were uniformly distributed, we could simply choose the same letter
twice, since $S_i(\omega)\subseteq S_{i+1}(\omega)$. Restricting the
words to the given sets changes the distribution of their letters.
To measure this change, we use the relative entropy of a distribution
$P$ on $\Omega$ with respect to the uniform distribution $\mu$,
\[
      D_P=\KL(P\Vert\mu)=
      \sum_{\omega:P(\omega)>0}P(\omega)\log\frac{P(\omega)}{\mu(\omega)},
\]
where we use natural logarithms. We use relative entropy because
conditioning a uniform word on a set of density at least $1/q$ costs
at most $\log q$ in relative entropy, independently of the length
of the word. We will distribute this bound over the coordinates.

We first consider a single coordinate. Let $P$ and $Q$ be the two
distributions of the next letter and put $D=D_P+D_Q$. A
\emph{coupling} of $P$ and $Q$ is a joint distribution with these
marginals. For $F\subseteq\Omega$, let $\Gamma F$ consist of all
letters $\omega'$ for which $S_i(\omega)\subseteq S_{i+1}(\omega')$
for some $\omega\in F$.

\begin{lemma}\label{lem:coupling}
      There is a coupling of $X\sim P$ and $Y\sim Q$ satisfying
      \[
            \Pr(S_i(X)\not\subseteq S_{i+1}(Y))
            \le (1+2/\beta)D+2\sqrt{2rD}.
      \]
\end{lemma}
\begin{proof}
      Our aim is to pair as much of the probability mass of $P$
      as possible with letters of $Q$ containing the corresponding
      support. For any set $F$, at most $Q(\Gamma F)$ of its mass
      $P(F)$ can be paired in this way. By the max-flow min-cut
      theorem, the minimum probability of a failed inclusion is exactly
      \begin{equation}\label{eq:defect}
            \max_{F\subseteq\Omega}\{P(F)-Q(\Gamma F)\}.
      \end{equation}
      Indeed, send flow from a source to left letters with capacities
      $P$, across allowed inclusions with unlimited capacity, and from
      right letters to a sink with capacities $Q$. The minimum cut has
      value one minus \eqref{eq:defect}. Any coupling sends its successful
      mass through this network, and a maximum flow can be completed
      to a coupling by pairing the remaining masses arbitrarily.

      We first analyse how much larger $\Gamma F$ is than $F$ under
      the uniform distribution. Choose a maximiser $F$ in
      \eqref{eq:defect} and add all left letters whose supports contain
      a support already selected. This leaves $\Gamma F$ unchanged and
      cannot decrease $P(F)$. Let $A$ be the vertices whose singletons
      are selected, and let $\mathcal E$ consist of the selected
      two-element supports disjoint from $A$. Now $F$ consists of
      precisely the letters whose support meets $A$ or belongs to
      $\mathcal E$. The same description holds for $\Gamma F$ with the
      next layer's supports. Since the pairs in $\mathcal E$ avoid $A$,
      $\mu(F)$ is $a_i(A)$ plus the mass of letters with support in
      $\mathcal E$, and likewise $\mu(\Gamma F)$ with $a_{i+1}(A)$.
      The mass of any given two-element support
      is nondecreasing from one layer to the next. Hence
      $\mu(\Gamma F)-\mu(F)\ge a_{i+1}(A)-a_i(A)$. With $p=p_A$ and
      $v=p(1-p)$, \eqref{eq:shift}, $u\ge w$ and the \no\ bound of
      \cref{lem:cut} therefore give
      \begin{equation}\label{eq:exp}
            \mu(\Gamma F)-\mu(F)
            \ge \frac{\lambda}{2b}u(\partial A)\ge\beta v .
      \end{equation}

      We next bound how much the two probabilities can change when
      replacing $\mu$ by $P$ and $Q$, respectively. For the fraction
      $1-r$ of the letters with $j\ne1$, membership in either set
      only depends on whether the first component lies in $A$.
      Thus, both uniform probabilities lie in $[(1-r)p,(1-r)p+r]$
      and differ from $p$ by at most $r$. Since $a\mapsto a(1-a)$
      is $1$-Lipschitz on $[0,1]$, the corresponding Bernoulli
      variances are at most $v+r$.

      The dependence on $v$ is important. It allows us to use the
      increase of $\beta v$ in \eqref{eq:exp} to offset part of the
      change in the probabilities. More precisely, for an event $B$
      with $\mu(B)=a$ we use the estimate
      \begin{equation}\label{eq:hell}
            |P(B)-a|\le D_P+2\sqrt{a(1-a)D_P}.
      \end{equation}
      To see it, put $\zeta_\omega=\sqrt{P(\omega)}-\sqrt{\mu(\omega)}$.
      The inequality $-\log x\ge1-x$ applied to
      $\sqrt{\mu(\omega)/P(\omega)}$ on the support of $P$ yields
      $\sum_\omega \zeta_\omega^2\le D_P$.
      Since the probabilities in both distributions sum to one, we have
      \[
            P(B)-a=\sum_\omega(\ind_B(\omega)-a)
            \bigl(2\sqrt{\mu(\omega)}\zeta_\omega+\zeta_\omega^2\bigr).
      \]
      The terms containing $\zeta_\omega^2$ contribute at most $D_P$
      in absolute value. By Cauchy--Schwarz the remaining terms contribute
      at most $2\sqrt{a(1-a)D_P}$, since
      $\sum_\omega\mu(\omega)(\ind_B(\omega)-a)^2=a(1-a)$.

      Apply \eqref{eq:hell} to both marginals in \eqref{eq:defect} and
      subtract the gain in \eqref{eq:exp}. Since
      $\sqrt{D_P}+\sqrt{D_Q}\le\sqrt{2D}$, the failure probability is at most
      \[
            D+2\sqrt{2(v+r)D}-\beta v
            \le (1+2/\beta)D+2\sqrt{2rD},
      \]
      where $2\sqrt{2vD}-\beta v\le2D/\beta$ by maximising over $\sqrt v$.
\end{proof}

We now apply \cref{lem:coupling} to all $d$ coordinates. Notice that
the first term of the bound is linear in $D$. Its sum will therefore
be bounded independently of $d$. The second term has a factor of
$\sqrt r$, which we can make small by our choice of $R$.

\begin{lemma}\label{lem:large}
      In the \no\ case of \cref{lem:cut}, any two sets of density
      at least $1/q$ in successive layers have an arc from the earlier
      set to the later one if, for $B=2q$,
      \begin{equation}\label{eq:no-bound}
            (1+2/\beta)B+2\sqrt{2rdB}<k+1 .
      \end{equation}
\end{lemma}
\begin{proof}
      Let $X,Y$ have the uniform word distribution conditioned on the
      respective sets. Reveal the two words jointly one coordinate at a
      time. Given both prefixes, apply \cref{lem:coupling} to the two
      next-letter laws, each conditioned on its own prefix. This
      preserves each word's prescribed law.

      Let $D_j$ be the sum of the two conditional relative entropies
      in step $j$. By the chain rule for relative entropy~\cite[Section~2.5]{CT06},
      \[
            \sum_{j=1}^d\E D_j
            =\KL(\mathcal L(X)\Vert\mu^d)+\KL(\mathcal L(Y)\Vert\mu^d)
            \le 2\log q\le B .
      \]
      Indeed, for a product law conditioned on a set, the likelihood
      ratio on that set is the reciprocal of its density, so each relative
      entropy is $\log(1/\text{density})\le\log q$. The logarithm
      of this ratio is the sum of the conditional log likelihood ratios.
      Summing the estimate of \cref{lem:coupling} and using
      $\sum_j\E\sqrt{D_j}\le\sqrt{d\sum_j\E D_j}$ bounds the expected
      number of failures by the left side of \eqref{eq:no-bound}.
      Since the number of failures is integral, some pair has at most
      $k$ failures and hence is an arc.
\end{proof}

It remains to choose the parameters so that the two requirements
on $k$ hold simultaneously.
By \cref{lem:rank}, we should choose $k$ small compared with $L$,
say $k=\lfloor\xi L\rfloor$ for a small constant $\xi$. Dividing
the left-hand side of \eqref{eq:no-bound} by $L$ gives
\[
      \frac{B}{L}+\frac{2B}{\beta L}+2\sqrt{2rB}.
\]
Thus, for \cref{lem:large} we want $r$ small and $\beta L$ large.
On the other hand, the second term of \eqref{eq:yes-bound} is at most
$2\beta L/(h\xi)$. We can satisfy both requirements by choosing a
large constant $K$, choosing $h$ sufficiently large compared with $K$
and finally setting $L=\lceil K/\beta\rceil$. This ensures that
$K\le\beta L\le K+1$ even though $\beta$ depends on the cut instance.

\begin{proof}[Proof of \cref{lem:layers}]
      We choose the parameters so that \eqref{eq:yes-bound} and
      \eqref{eq:no-bound} hold simultaneously. Recall that $B=2q$
      and $C=400$. Before applying \cref{lem:cut}, we set
      \[
            \xi=\frac1{8Cq},\quad
            R=\left\lceil\frac{128 B}{\xi^2}\right\rceil,\quad
            K=\left\lceil\frac{12B}{\xi}\right\rceil,\quad
            h=\left\lceil\frac{16q(K+1)}{\xi}\right\rceil .
      \]
      After rounding the edge weights and computing $\beta=h/(2bRW)$,
      take
      \[
            L=\lceil K/\beta\rceil,\qquad d=L^2,\qquad
            k=\lfloor\xi L\rfloor .
      \]
      We first verify \eqref{eq:no-bound}. Since $W\ge h$, we have
      $0<\beta\le1$. Using $L\ge K/\beta$ and $r=1/R$, we obtain
      \[
            (1+2/\beta)B+2\sqrt{2rdB}
            \le 3B/\beta+\xi L/4\le \xi L/2<k+1 .
      \]
      Indeed, $3B/\beta\le\xi L/4$ by our choice of $K$, and
      $2\sqrt{2rdB}=2L\sqrt{2B/R}\le\xi L/4$ by our choice of $R$.
      Thus, \cref{lem:large} gives the desired arc in the \no\ case.

      For \eqref{eq:yes-bound}, note that $\xi L\ge\xi K\ge1$,
      $k+1>\xi L$ and
      $\beta L\le K+\beta\le K+1$. Hence,
      \[
            (2k+1)C/L+\frac{2d\beta}{h(k+1)}
            \le 3C\xi+\frac{2(K+1)}{h\xi}\le\frac1{2q}.
      \]
      Hence \cref{lem:rank} gives the required partitions.

      The factor $b=2q$ of $|\Omega|$ shows that $q$ divides $N$.
      Finally $W\le h+W_0(h)+1$. Thus $\beta$ is bounded away from
      zero by a constant depending only on $q$ and the word length
      $d$ is bounded in terms of $q$ alone. The alphabet has polynomial
      size in $n$. All words and all pairs in adjacent layers can be
      enumerated in polynomial time for fixed $q$.
\end{proof}

\end{document}